# Simulating Electron Energy-Loss Spectroscopy and Cathodoluminescence for Particles on a Semi-Infinite Substrate Using the Discrete Dipole Approximation

**Alexander A. Kichigin[1], Maxim A. Yurkin[2], Mingjian Wu[1], Yi Wang[3], Xingchen Ye[3], Benjamin Apeleo Zubiri[1], Erdmann Spiecker[1*]**

*[1]Institute of Micro- and Nanostructure Research (IMN) & Center for Nanoanalysis and Electron Microscopy (CENEM), Friedrich-Alexander-Universität (FAU) Erlangen-Nürnberg, Interdisciplinary Center for Nanostructured Films (IZNF), Cauerstraße 3, 91058 Erlangen, Germany*

*[2]Université Rouen Normandie, INSA Rouen Normandie, CNRS, CORIA UMR 6614, Rouen, France*

*[3]Department of Chemistry, Indiana University, Bloomington, Indiana 47405, United States*

**Corresponding author: erdmann.spiecker@fau.de*

## Abstract

Electron energy-loss spectroscopy (EELS) and cathodoluminescence (CL) map plasmonic excitations with nanometer resolution, but quantitative interpretation is hindered by a systematic mismatch between experiment and simulation: nanoparticles are almost always supported by a substrate, whereas simulations are commonly performed in vacuum, in a homogeneous effective medium, or with a finite discretized support. Here, we extend the discrete dipole approximation (DDA) for EELS and CL to particles on a semi-infinite planar substrate. Only the particle is discretized; the substrate is accounted for through the complete Green’s tensor of the interface, including the Sommerfeld-integral terms, while the incident and auxiliary fields of an electron crossing the interface at arbitrary tilt are derived analytically in the image approximation. The formulation reduces continuously to the perpendicular- and parallel-beam limits and is implemented in the open-source code ADDA. A model silver nanodisk illustrates the substrate-induced redshift and the convergence to the vacuum response with increasing particle–substrate separation. We then quantitatively reproduce experimental results for three supported systems: EELS maps of a silver nanotriangle on a silicon nitride membrane at four resonance energies; substrate-induced mode splitting in a gold nanotetrahedron on carbon, with EELS maps acquired at tilt angles of 0° and 54° revealing a 1.94 eV mode localized at the substrate-proximal corners and a 2.30 eV mode at the upper apex; and CL maps of a gold ridge nanoantenna on a gold substrate, demonstrating applicability to metal-on-metal geometries. These results establish a practical route to substrate-aware electron-beam nanophotonics without discretizing macroscopic support volumes.

Keywords: electron energy-loss spectroscopy, cathodoluminescence, discrete dipole approximation, substrate, plasmon resonance

# 1. Introduction

Fast-electron spectroscopies have become central tools in nanophotonics, combining deep-subwavelength excitation with spectroscopic access to bright, dark, and higher-order optical modes.[1–3] In the scanning transmission electron microscope (STEM), electron energy-loss spectroscopy (EELS) measures the energy transferred from a focused electron probe to excite the specimen, whereas cathodoluminescence (CL) detects photons emitted in response to electron-beam excitation. Together, these complementary techniques provide insights into local near-field excitation, radiative out-coupling, and modal symmetry in individual plasmonic particles and assemblies.[4,5]

Quantitative interpretation of EELS and CL requires modeling both the field of the moving electron and the particle response. Analytical solutions exist for simple geometries, and numerical approaches such as the boundary-element method (BEM),[6–8] finite-difference time-domain (FDTD),[9,10] discontinuous Galerkin time-domain methods,[11] and the discrete dipole approximation (DDA)[12–14] are widely used for realistic particle shapes. DDA is particularly attractive for chemically synthesized, fully three-dimensional nanoparticles because it discretizes the particle volume rather than its surface and naturally accommodates arbitrary shapes and internal material distributions.[15–17]

A persistent difficulty is that the experimental geometry is almost never a particle in vacuum. Nanoparticles are supported on amorphous carbon, silicon nitride, oxides, graphene, or metal films.[18–21] The substrate modifies plasmon energies, linewidths, and modal symmetries: in the simplest case, dielectric screening by the substrate redshifts localized surface plasmon resonances (LSPRs), but realistic geometries also exhibit lifted degeneracies, substrate-induced mode splitting, and strongly site-dependent energy shifts.[18–21] A landmark example is the EELS tomography study of a silver nanocube by Nicoletti et al.,[22] which revealed substrate-induced splitting of the corner modes into two energetically distinct resonances localized at the substrate-proximal and substrate-distal corners. Nevertheless, the substrate is often omitted even in detailed comparisons between experiment and simulation, largely because efficient substrate-aware simulation tools have been lacking. For example, in their study of plasmon modes in Au@Ag nanocube assemblies, Goris et al. explicitly state that “the influence of the SiN support is neglected” in the BEM simulations.[23] While such approximations may preserve the qualitative sequence of modes, they can compromise quantitative agreement with measured resonance energies and cannot describe substrate-induced symmetry breaking.

Several strategies for accounting for the substrate are in common use. First, the particle may be embedded in an effective homogeneous medium whose refractive index is tuned to reproduce one or several peak positions. This is computationally trivial (in DDA it amounts to a rescaling of the vacuum problem[24]) and can work for spectrally isolated resonances or for thin particles in full contact with the substrate, whose modes all sample essentially the same mixed environment. However, it artificially restores the symmetry that the substrate breaks. It cannot predict which part of a three-dimensional particle couples most strongly to the support, cannot describe top-versus-bottom mode splitting, and fails entirely for metallic substrates. Second, a finite substrate volume can be explicitly discretized together with the particle.[18,25] This can be accurate after careful convergence tests, but it dramatically increases the number of unknowns, introduces artificial lateral boundaries, and can make the substrate, rather than the particle of interest, dominate memory requirements and runtime.

The present work overcomes these limitations by combining the Green’s tensor for a semi-infinite substrate with the energy-budget DDA formulation of EELS and CL previously developed for an arbitrary host medium.[24] The interactions between the voxels are evaluated rigorously in the presence of the planar interface using the complete reflection Green’s tensor including the Sommerfeld-integral terms, as implemented in the surface mode of ADDA.[17] The incident and auxiliary fields of the fast electron, by contrast, are derived analytically within the image approximation, whose accuracy is carefully assessed below. The resulting expressions describe electron trajectories crossing the interface at arbitrary tilt angles and continuously recover the perpendicular- and parallel-beam limits. The main text focuses on the working equations and comparison with experiments, while the full derivation, limiting cases, and implementation details are provided in the Supporting Information. An early version of this substrate-aware framework was recently used to interpret STEM-EELS measurements of colloidal Cu nanotetrahedra on a carbon support, reproducing the observed corner modes and their substrate-induced redshift.[26] Here, we present the complete formulation, implementation, and validation of the method.

The article is organized around the application of the theory to experimental geometries. We first summarize the substrate-aware DDA formulation and the numerical beam-scan strategy. EELS simulations of a silver nanodisk then illustrate the substrate-induced redshift and the convergence to the vacuum limit with increasing particle–substrate separation. Three experimental comparisons follow: a silver triangular nanoplate on a silicon nitride membrane, representing the simple case of a thin particle in contact with the substrate, whose modes are redshifted while the symmetry between the corners is preserved, and for which the simulations reproduce the experimental plasmon maps at four resonance energies; a gold nanotetrahedron on carbon, for which the corner modes split into energetically distinct substrate-proximal and substrate-distal resonances – a manifestation of substrate-induced symmetry breaking that cannot be captured by an effective-medium model; and a gold ridge nanoantenna on a gold substrate, for which CL simulations validate the treatment of metal-on-metal geometries.

## 2. Results & Discussion

### 2.1. Substrate-aware DDA formulation for EELS and CL

We consider a finite nonmagnetic particle with permittivity distribution $\varepsilon_{\mathrm{p}}(\mathbf{r})$ (corresponding to refractive index $m_{\mathrm{p}}(\mathbf{r})$) located entirely in medium 1 (with relative permittivity $\varepsilon_1 = m_1^2$, typically vacuum) above the planar interface $z = 0$, with a semi-infinite substrate of permittivity $\varepsilon_2 = m_2^2$ filling the lower half-space (Figure 1). The total field inside the particle satisfies the volume integral equation[15,27]

$$
\begin{aligned}
\mathbf{E}(\mathbf{r}) = {} & \mathbf{E}_{\mathrm{inc}}(\mathbf{r}) + k^2 \lim_{V_0 \to 0} \int_{V_{\mathrm{int}} \backslash V_0} \mathrm{d}^3\mathbf{r}' [m^2(\mathbf{r}') - 1] \left[\overline{\mathbf{G}}(\mathbf{r}, \mathbf{r}') + \overline{\mathbf{R}}(\mathbf{r}, \mathbf{r}')\right] \cdot \mathbf{E}(\mathbf{r}') \\
& - \frac{m^2(\mathbf{r}) - 1}{3} \mathbf{E}(\mathbf{r}),
\end{aligned}
\tag{1}
$$

where $\mathbf{E}_{\mathrm{inc}}(\mathbf{r})$ is the incident field of the electron, $m(\mathbf{r}) = m_{\mathrm{p}}(\mathbf{r})/m_1$ is the relative refractive index, $k = m_1\omega/c$ is the wavenumber in medium 1, with $\omega$ the angular frequency and $c$ the speed of light in vacuum; $V_0$ is an infinitesimal volume around the integration singularity, $\overline{\mathbf{G}}$ is the free-space dyadic Green’s tensor and $\overline{\mathbf{R}}$ the tensor reflected from the planar interface (Figure 1), both evaluated for points $\mathbf{r}$ and $\mathbf{r}'$ in the upper half-space.

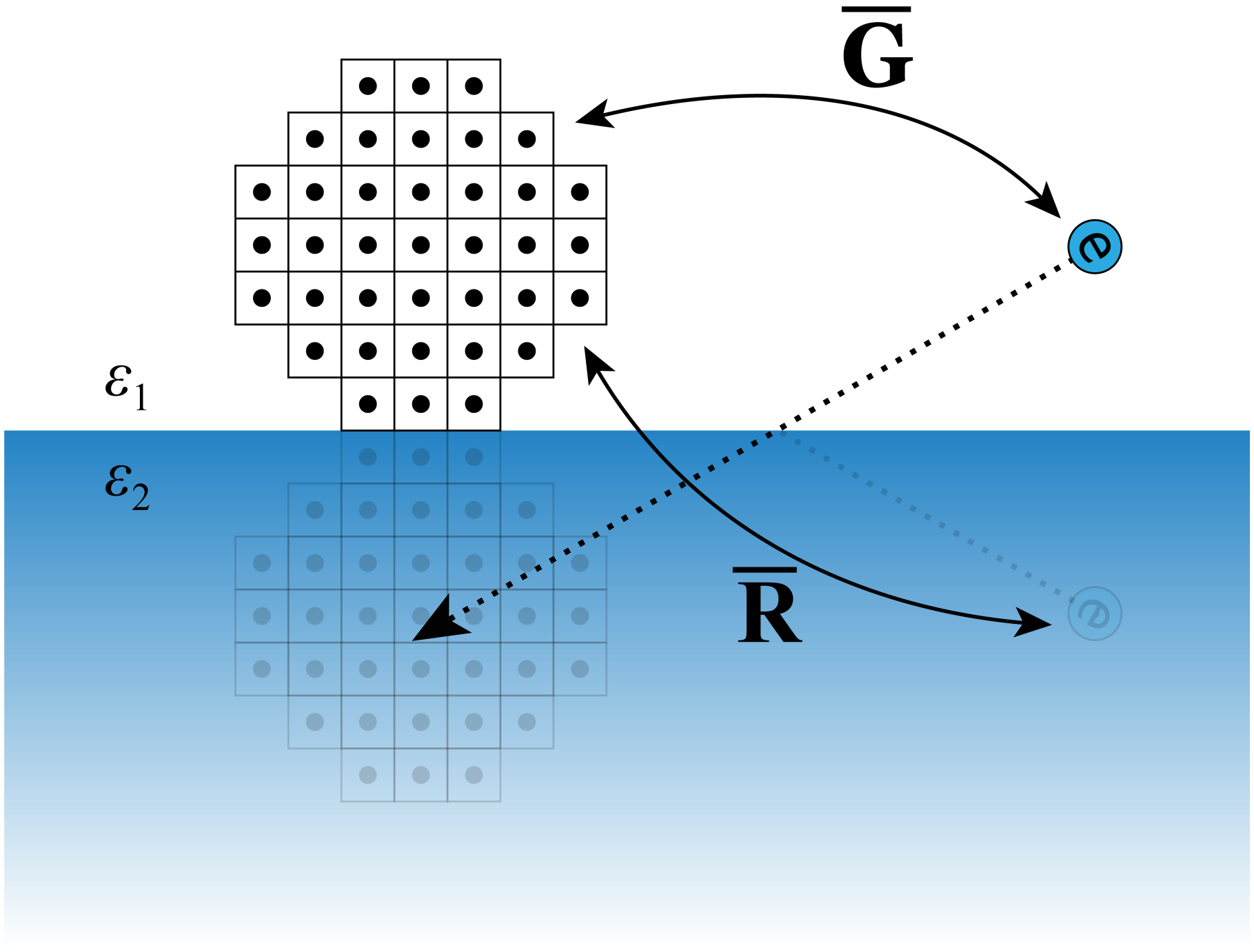

**Figure 1.** Concept of the substrate-aware DDA. The particle above the interface (medium with permittivity $\varepsilon_1$) is discretized into cubical voxels (the only discretized object in the simulation) and creates a mirror image of the same particle in the substrate (medium with permittivity $\varepsilon_2$). The real electron interacts with the voxels through the free-space Green’s tensor $\overline{\mathbf{G}}$, whereas the mirror image of the electron interacts with the particle through the reflection tensor $\overline{\mathbf{R}}$, whose electrostatic image part is given by eq 2. The dotted line shows the tilted electron trajectory crossing the interface, together with its mirror image trajectory.

In DDA, the particle volume is represented by cubical voxels (discretization elements) centered at positions $\mathbf{r}_j$ with polarizations $\mathbf{P}_j$, whose interaction is further approximated as that of point dipoles. The substrate itself is not discretized – it enters eq 1 only through $\overline{\mathbf{R}}$. Crucially, $\overline{\mathbf{R}}$ is evaluated in complete form, as the sum of the electrostatic image term,

$$\overline{\mathbf{R}}_{\mathrm{im}}(\mathbf{r}, \mathbf{r}') = r_{\mathrm{st}} \overline{\mathbf{G}}(\mathbf{r}, \mathbf{r}'_{\mathrm{im}})\left(\overline{\mathbf{I}} - 2\mathbf{e}_z \otimes \mathbf{e}_z\right), \qquad r_{\mathrm{st}} = \frac{\varepsilon_1 - \varepsilon_2}{\varepsilon_1 + \varepsilon_2}, \tag{2}$$

and of the remaining dynamic corrections expressed through Sommerfeld integrals, following the rigorous surface-mode implementation of ADDA[17] (explicit expressions in Section S3 in the Supporting Information). Here, $\mathbf{r}'_{\mathrm{im}}$ is the mirror image of $\mathbf{r}'$, $r_{\mathrm{st}}$ is the electrostatic reflection (image) coefficient, $\overline{\mathbf{I}}$ is the identity tensor, and $\mathbf{e}_z$ the unit vector along the interface normal (the $z$ axis).

Once eq 1 is solved, the particle-induced EELS probability $P_{\mathrm{EELS}}$ is obtained from the same energy-budget logic as in the arbitrary-host-medium theory:[24,28] instead of integrating the induced field along the infinite electron trajectory, the energy loss is computed as an integral over the particle volume $V_{\mathrm{int}}$,

$$P_{\mathrm{EELS}}(\hbar\omega) = \frac{2W_{\mathrm{enh}}}{\pi\hbar^2\omega}, \qquad W_{\mathrm{enh}} = -\frac{\omega}{2} \int_{V_{\mathrm{int}}} \mathrm{d}^3\mathbf{r}\, \mathrm{Im}[\mathbf{E}_{\mathrm{a}}(\mathbf{r}) \cdot \mathbf{P}(\mathbf{r})]. \tag{3}$$

Here, $\hbar$ is the reduced Planck constant, $\mathbf{P}(\mathbf{r})$ is the polarization density induced in the particle, $W_{\mathrm{enh}}$ is the enhancement power of the energy-budget formulation (extra emission by the electron induced by the particle), and $\mathbf{E}_{\mathrm{a}}$ is the auxiliary field – the field generated by the complex-conjugated electron current in the same substrate geometry.[24,28] Equation 3 is efficient because $\mathbf{P}(\mathbf{r})$ is already computed by the DDA solver and $\mathbf{E}_{\mathrm{a}}(\mathbf{r})$ is analytic at any position. For CL, the primary simulated quantity, the probability $P_{\mathrm{CL}}$, is obtained from the scattered power $W_{\mathrm{sca}}$ – radiated by the induced polarization into the far field,

$$P_{\mathrm{CL}}(\hbar\omega) = \frac{2W_{\mathrm{sca}}}{\pi\hbar^2\omega}, \tag{4}$$

integrated over the collection solid angle of the experiment (the upper hemisphere for the parabolic-mirror geometry considered below); detector-dependent factors are treated as a normalization unless angularly resolved measurements are modeled explicitly.

The analytical incident and auxiliary fields, $\mathbf{E}_{\text{inc}}$ and $\mathbf{E}_{\text{a}}$, are derived for an electron crossing the interface at arbitrary tilt. The full tilted expression consists of the homogeneous full-line electron field, $\mathbf{E}_{\text{full}}$ and $\mathbf{E}_{\text{a,full}}$, and two half-line corrections expressed through incomplete modified Bessel functions:[29,30] one from the real trajectory segment below the interface, $\mathbf{E}_{\text{tr}}$ and $\mathbf{E}_{\text{a,tr}}$, and one from its reflected image segment, $\mathbf{E}_{\text{ref}}$ and $\mathbf{E}_{\text{a,ref}}$ (Section S5 in the Supporting Information),

$$\mathbf{E}_{\text{inc}} = \mathbf{E}_{\text{full}}^{(\text{r})} + r_{\text{st}}[\mathbf{E}_{\text{tr}} + \mathbf{E}_{\text{ref}}], \qquad \mathbf{E}_{\text{a}} = \mathbf{E}_{\text{a,full}} + r_{\text{st}}[\mathbf{E}_{\text{a,tr}} + \mathbf{E}_{\text{a,ref}}], \tag{5}$$

with the same electrostatic image coefficient $r_{\text{st}}$ as in eq 2. The perpendicular and parallel beam geometries are recovered as limiting cases (Section S5.3 in the Supporting Information), which both provides a code check and clarifies the physical meaning of individual components.

The two ingredients of the theory are deliberately treated at different levels of approximation. The interaction between the voxels (the part that determines the self-consistent particle response and hence the resonance energies) is calculated with the complete Green’s tensor of the interface, including the Sommerfeld-integral terms.[17] The incident and auxiliary electron fields, in contrast, are evaluated in the image approximation, i.e., retaining only the image terms of the reflection and transmission tensors, eq 2, which yields closed-form expressions. Three considerations justify this approximation. First, the image parts of the interface tensors scale as $R^{-3}$ with the source–observation distance $R$, whereas the Sommerfeld corrections scale only as $R^{-1}$ (Section S6 in the Supporting Information); the norms of the interface tensors are therefore largest exactly where the image method becomes exact – for source and observation points close to the interface and to each other. Second, this is precisely the regime relevant for supported nanoparticles, which are small compared to the wavelength and sit directly on the interface, where the electron field is at its maximum. Third, the resonance energies are determined by the self-consistent particle response, which is always computed with the complete Green’s tensor; the terms omitted from the incident field are smooth, long-range corrections and are therefore expected to affect the absolute amplitude of the plasmon peaks rather than their spectral position. The approximation becomes less accurate with increasing distance from the beam axis, from the interface, and from the beam entry point, where transition radiation from the interface crossing becomes significant; this mainly affects the absolute magnitude of the loss probability (Section S6 in the Supporting Information). We therefore focus the comparisons below on peak positions, normalized plasmon maps, and relative mode assignments – the quantities of primary interest in electron-beam plasmonics.

For dielectric substrates, the validity of the semi-infinite approximation must be assessed in view of the finite thickness of the electron-transparent membranes used in TEM. The relevant length scale is the penetration depth of the plasmonic near field into the substrate, which is governed by the spatial extent of the excited mode rather than by the particle thickness alone. The silver nanotriangle discussed below (220 nm wide and 10 nm thick) supports in-plane modes that extend over its entire side length, so that their near field extends several tens of nanometers into the support, comparable to or larger than the thickness of the 30 nm silicon nitride membrane. The response then also includes the vacuum behind the membrane, and we describe the membrane by a semi-infinite substrate with an effective (average) refractive index intermediate between those of silicon nitride and vacuum (Methods, Section 4.5). In the opposite limit, where the near field decays within the membrane thickness, the bulk refractive index of the substrate material applies directly. For the bulk metallic substrate in the CL study discussed below, the semi-infinite approximation is well justified, as field penetration into the metal is limited to a skin depth of a few tens of nanometers.

## 2.2. Numerical Implementation and Beam-Scan Construction

The formulation is implemented in the open-source code ADDA,[16,17] extending the EELS/CL workflow developed previously for an arbitrary host medium.[24] A single ADDA run computes the response for one loss energy and one beam trajectory; spectra and maps are generated by the Python library ADDAwrapper through automated runs over the desired energy grid and beam positions. Optical constants of Ag and Au are taken from Babar and Weaver[31] and linearly interpolated over the simulated energy grid (for the Au nanoantenna, see Methods); substrate optical constants are treated similarly when dispersive data are available, otherwise constant refractive indices are stated explicitly for the relevant energy range.

The singular field of the electron requires a consistent scan convention. As in the previous implementation,[24] perpendicular-beam trajectories are chosen to strike exactly in the middle between the voxel centers, which keeps the singular source away from these centers while preserving the experimental scan geometry to within the discretization error. For tilted beams, where no trajectory can be simultaneously centered with respect to all voxel layers, the trajectory is placed as close as possible to the interstitial positions. In both cases, the distance $b$ between a voxel center and the electron line is additionally thresholded from below: if $b < d/2$ then $b$ is set to $d/2$, where $d$ is the voxel size. This regularization suppresses the unphysical divergence of the incident field at voxels intersected by the beam and produces smooth plasmon maps, including the case of penetrating trajectories, for which the theory is not yet fully rigorous.[24]

## 2.3. Controlled Substrate Redshift and Convergence to the Vacuum Limit

We first isolate the substrate effect using a model silver nanodisk (diameter 50 nm, thickness $h$ = 10 nm, discretized into 0.5 nm voxels) above a planar support with a refractive index of 2. Figure 2 compares the EELS probability of the disk, probed by a 100 keV electron passing at its rim, in vacuum, in contact with the substrate, and at increasing separations from the interface. The supported disk exhibits the expected redshift of the dominant plasmon resonance from 2.74 eV in vacuum to 2.02 eV on the substrate. This shift arises because the polarizable lower half-space screens the induced surface charges: each charge at the particle bottom interacts attractively with its image in the substrate, lowering the restoring force and hence the resonance energy.[18,22] With increasing particle–substrate separation, the substrate-induced shift gradually diminishes and the spectrum converges to the vacuum response. A separation of only $h/2$ already removes most of the shift (peak at 2.52 eV), while at separations of $4h$ and above, the spectrum coincides with that in vacuum within the energy-grid resolution of 0.01 eV, confirming that the vacuum limit is correctly recovered. The corresponding CL spectra calculated for the same geometries are presented in the Supporting Information (Section S8, Figure S2), revealing the same redshift accompanied by a substrate-induced suppression of the collected emission.

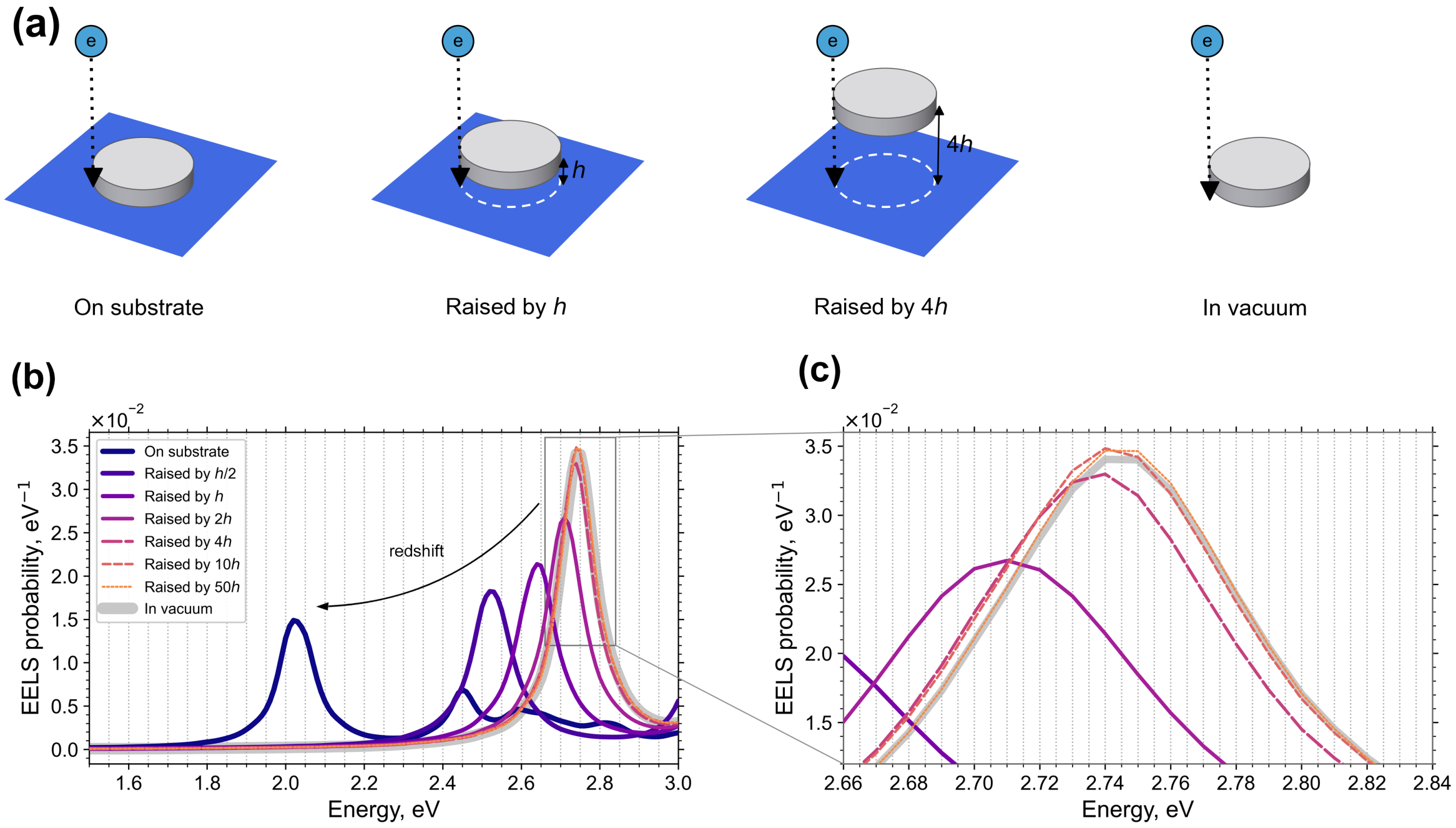

**Figure 2.** Substrate-induced redshift of an Ag nanodisk and convergence to the vacuum limit. (a) Simulation geometries: the disk (diameter 50 nm, thickness $h$ = 10 nm) on the semi-infinite substrate (blue), raised by $h$ and $4h$ above it, and in vacuum; only the disk is discretized – the substrate is accounted for analytically. Dashed circles mark the original disk position, vertical arrows the lift-off distance, and the dotted arrow the electron trajectory at the disk rim. (b) EELS spectra for a 100 keV electron passing at the disk rim: on the substrate (dark blue), at separations from $h/2$ to $50h$ (purple to orange), and in vacuum (thick grey line); the substrate shifts the dominant resonance from 2.74 to 2.02 eV. (c) Magnified view of the boxed region in (b): with increasing separation the spectra converge to the vacuum response, and from $4h$ onward they are indistinguishable from it on the 0.01 eV energy grid.

## 2.4. Silver Nanotriangle: Quantitative Agreement in Plasmon Maps and Resonance Energies

The first comparison with experiment uses STEM-EELS measurements of a silver triangular nanoplate (side length 220 nm, thickness 10 nm) on a 30 nm silicon nitride membrane. Analysis of the experimental spectra at different beam positions reveals four resonances at 1.03, 1.49, 1.70, and 1.98 eV. At these energies plasmon maps are extracted (Methods, Section 4.3). In the simulations, the triangular nanoplate is modeled as a right regular prism on a semi-infinite substrate with an effective refractive index of 1.8, yielding the corresponding resonances at 0.97, 1.49, 1.71, and 1.98 eV – within 0.01 eV of the experimental values for the three higher-energy modes. This agreement is much better than the experimental energy resolution of 0.12 eV, as determined from the width of the zero-loss peak. We recall that the energy resolution limits the separation of spectrally overlapping resonances rather than the accuracy with which the position of a resolved peak is determined. Importantly, the close agreement is achieved with a single adjustable parameter, the effective refractive index of the substrate, which shifts all resonances in the same direction. The relative positions of the resonances are thus a genuine prediction of the model rather than the result of individual fits. The largest deviation, 1.03 eV in experiment versus 0.97 eV in simulation for the lowest-energy, corner-localized mode, can likely be attributed to the perfectly sharp corners of the model prism, in contrast to the rounded corners of the real triangular nanoplate. Corner-localized modes are known to be highly sensitive to the local corner geometry, with sharper corners giving rise to lower resonance energies.[32] The simulated resonance energies were determined from EELS spectra calculated at ten beam positions along a symmetry axis of the triangle (Section S9, Figure S3 in the Supporting Information). Figure 3 presents a side-by-side comparison of experiment and simulation, showing the annular dark-field (ADF) STEM overview image of the particle (Figure 3a), the experimental plasmon maps at the four resonance energies (Figure 3b–e), the top view of the simulation model (Figure 3f), and the simulated plasmon maps at the corresponding energies (Figure 3g–j). The intensity variations across the nanoplate in the ADF image are attributed to diffraction contrast (bend contours of the slightly bent crystalline plate) rather than to thickness variations. The sequence of corner, edge, and higher-order triangular patterns is reproduced mode by mode.

Despite this good overall agreement, minor differences in the spatial intensity distributions remain. Owing to the finite energy resolution (0.12 eV, which is also the width of the energy window over which the maps are integrated), each experimental map contains contributions from a finite range of loss energies, whereas each simulated map is evaluated at a single loss energy. This difference can account for residual discrepancies in map sharpness and relative intensity, particularly where neighboring resonances overlap spectrally (e.g., the 1.49 and 1.70 eV modes both exhibit intensity along the edges).

In principle, the finite experimental energy resolution could be accounted for by convolving the simulated response with the experimental energy-resolution function and the integration window. This would require additional simulations on a fine energy grid around each resonance and a corresponding increase in computational cost, but would primarily affect the sharpness and relative intensities of the maps rather than the characteristic spatial patterns of the modes. The essential point remains that accounting for the substrate through the semi-infinite formulation, at a small additional computational cost, allows the spatial fingerprints and resonance energies of all four modes to be reproduced simultaneously. The only adjustable parameter is the effective refractive index of the substrate, introduced here to account for the finite membrane thickness, rather than an effective refractive index of a homogeneous medium surrounding the particle.

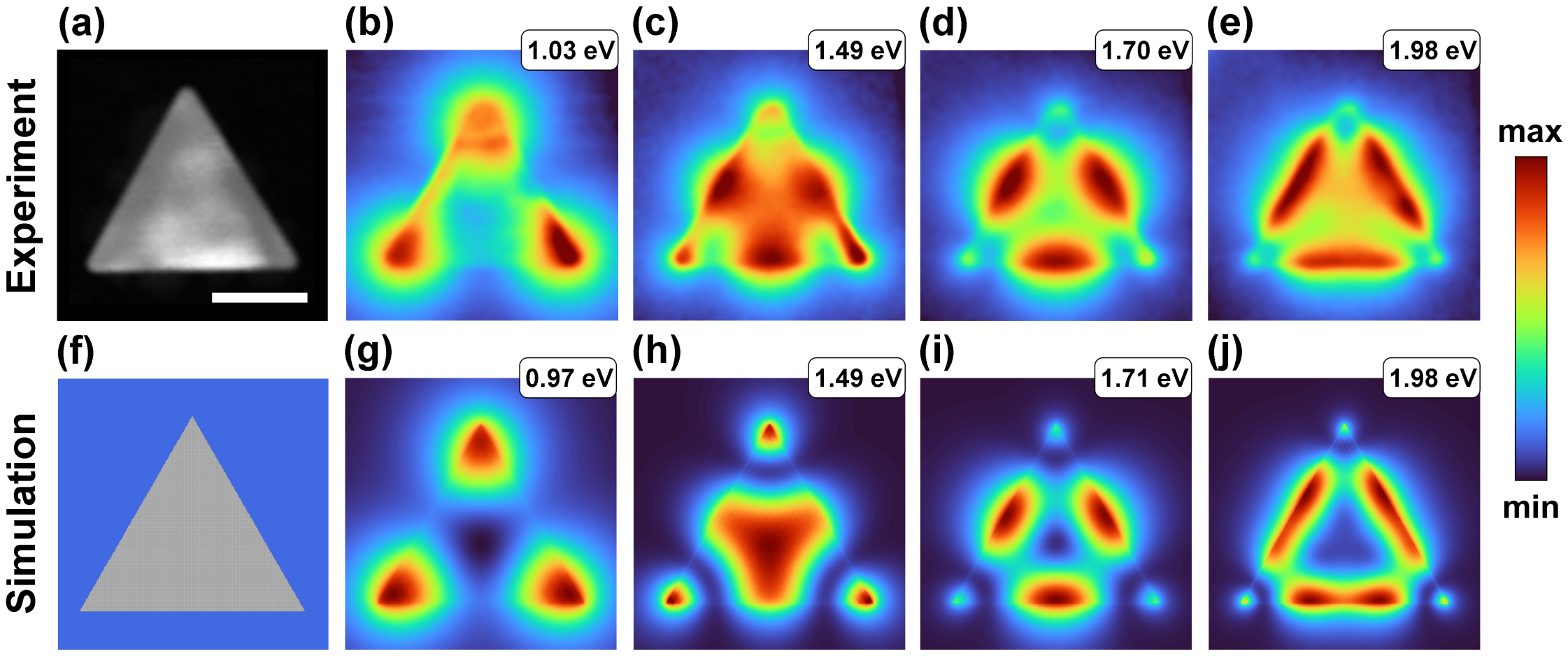

**Figure 3.** EELS of a supported Ag triangular nanoplate (side length 220 nm, thickness 10 nm) on a 30 nm $SiN_x$ membrane. (a) ADF STEM overview image (scale bar 100 nm). (b–e) Experimental plasmon maps at 1.03, 1.49, 1.70, and 1.98 eV. (f) Top view of the simulation model: the discretized triangular prism (gray) on the substrate (blue), which is accounted for analytically. Staircasing is hardly noticeable due to the fine level of discretization. (g–j) Substrate-aware DDA plasmon maps at the corresponding simulated resonances of 0.97, 1.49, 1.71, and 1.98 eV. Experimental maps integrate the response over a 0.12 eV (FWHM) energy window, whereas simulated maps are evaluated at a single energy. All plasmon maps share the color scale shown at the right of the figure.

## 2.5. Gold Nanotetrahedron: Substrate-Induced Mode Splitting Confirmed by Tilted EELS

The second experimental comparison examines a qualitatively different substrate effect: the splitting of otherwise degenerate modes of a single particle. An Au nanotetrahedron (edge length ≈ 45 nm) supported on an electron-transparent amorphous carbon film shows different EELS resonances at geometrically equivalent corners that, however, differ in their dielectric environment:

the three corners in contact with the substrate respond at 1.94 eV, whereas the top corner responds at 2.30 eV. In a top-view (0°) projection alone (Figure 4a–c), this assignment is ambiguous, because the projected positions of the top corner and the center of the basal face coincide and the position of the 2.30 eV response along the beam direction (i.e., its height above the substrate) cannot be verified. The same particle was therefore also measured at 54° tilt (Figure 4d–f), providing a side-view geometry that spatially separates substrate-proximal and substrate-distal corners. The 0° and 54° datasets, processed jointly with shared resonance energies (Methods, Section 4.3), confirm the mode assignment and magnitude of energy splitting (Figure 44b,c,e,f): at 54° the 1.94 eV signal remains localized at the bottom corners while the 2.30 eV signal is clearly displaced toward the top corner. This is not merely a uniform redshift. A homogeneous effective medium could be tuned to shift the overall spectrum, but it preserves the artificial symmetry of an infinite environment and therefore cannot distinguish the top from the bottom corners of the same particle: the free tetrahedron retains its point-group symmetry ($T_\mathrm{d}$), so all four corners are equivalent and their modes remain degenerate. The semi-infinite substrate breaks this symmetry and selectively redshifts the modes localized near the interface, in direct analogy to the substrate-split proximal/distal cube modes visualized tomographically by Nicoletti et al.[22] and to substrate-induced mode splitting reported for truncated nanospheres, where the supporting silicon nitride membrane was included by explicit discretization in electron-driven DDA simulations.[19] The tilted-beam DDA simulations with the electron trajectory at 54° crossing the interface (eq 5) reproduce both the 1.94 eV bottom-corner maps and the 2.27 eV top-corner maps in both viewing geometries, providing a direct interpretation of the experiment as substrate-induced mode splitting and localization. The residual 0.03 eV difference between the simulated (2.27 eV) and experimental (2.30 eV) top-corner energies is small compared to the experimental energy resolution of 0.12 eV and is consistent with the idealized model shape, whose uniform corner rounding only approximates the geometry of the real particle. We present this result as the key demonstration that the method captures physics that no effective-medium model can: the response of a single three-dimensional particle is split by its support, and the simulation assigns each component to its spatial origin. Single-corner EELS spectra computed with and without the substrate confirm this picture directly: in vacuum the bottom-corner and top-corner spectra coincide (2.32 eV), whereas on the substrate they split to 1.94 and 2.27 eV (Section S10, Figure S4 in the Supporting Information).

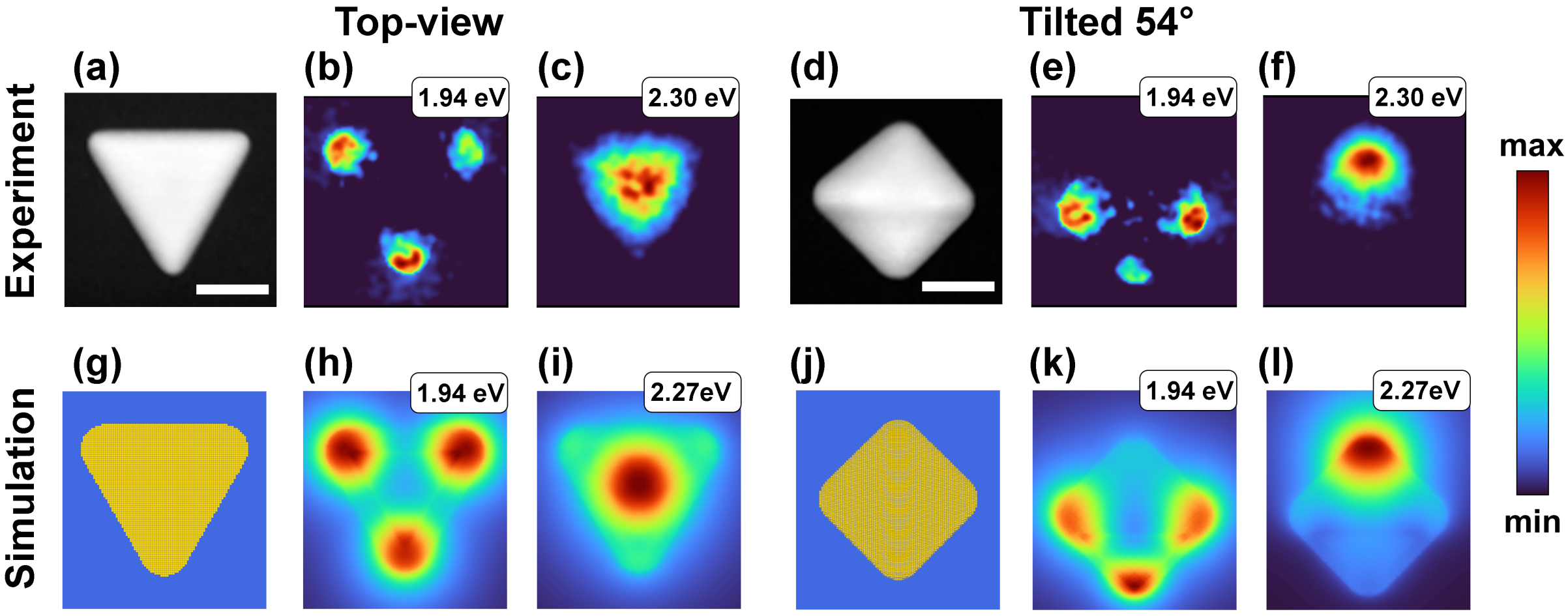

**Figure 4.** Substrate-induced mode splitting in an Au nanotetrahedron on carbon. (a) ADF STEM image at 0° tilt (scale bar 20 nm). (b,c) Experimental plasmon maps at 1.94 and 2.30 eV, showing the bottom-corner and top-corner responses. (d) ADF STEM image at 54° tilt (scale bar 20 nm). (e,f) Experimental plasmon maps at 1.94 and 2.30 eV in the side-view geometry, in which the substrate-proximal (1.94 eV) and substrate-distal (2.30 eV) responses are spatially separated. (g,j) Top-view and 54°-tilted views of the simulation model: the discretized rounded tetrahedron (gold) on the substrate (blue), which is accounted for analytically. (h,i) Simulated plasmon maps at 1.94 and 2.27 eV. (k,l) Simulated maps at 1.94 and 2.27 eV in the tilted geometry. Single-corner EELS spectra are shown in Section S10 in the Supporting Information. All plasmon maps share the color scale shown at the right of the figure.

## 2.6. Gold Nanoantenna on Gold: CL Simulation of a Metal-on-Metal Geometry

The third comparison demonstrates that the semi-infinite-substrate framework is not restricted to dielectric supports. A gold ridge nanoantenna on a bulk single-crystal gold substrate is a metal-on-metal configuration in which transmission EELS is not applicable (the substrate is opaque to the beam), but CL probes the radiative out-coupling of the electron-excited antenna modes. We compare our simulations with the angle-resolved CL experiments of Coenen et al.,[33] in which Fabry–Pérot-like surface-plasmon resonances of FIB-milled Au ridge antennas were mapped with 30 keV electrons and the emission was collected by a parabolic mirror covering the upper hemisphere.

The antenna is modeled as a rounded half-rod, 800 nm long, 120 nm wide, and 130 nm high, on a semi-infinite Au substrate described by the same dispersive optical constants as the particle (see Methods). The scattered (CL) signal is integrated over the upper hemisphere, matching the experimental collection geometry. Simulated CL maps at 600 and 700 nm reproduce the experimental standing-wave emission patterns along the antenna, including the number and positions of the antinodes (Figure 5; the experimental maps are shown in ref 33)Figure 5. Because the measured CL intensity additionally depends on the collection geometry, the antenna radiation pattern, reflection at the metal surface, and the transition-radiation background (the latter not included in the simulation), the comparison is made in terms of normalized emission maps and resonance wavelengths rather than absolute photon probabilities, consistent with the standard background-correction practice in CL experiments.[33] The two map wavelengths were selected by comparing the experimental wavelength–position scan with CL spectra simulated at three beam positions along the antenna axis: both peak near 600 nm and at 700–730 nm depending on the beam position (Section S11, Figure S5 in the Supporting Information). This validates the framework in its computationally and physically most demanding regime (an absorbing, highly reflective substrate) and opens electron-beam simulations of particle-on-mirror and metal-film-coupled plasmonic systems, in which the substrate is an active part of the resonator rather than a weak perturbation.

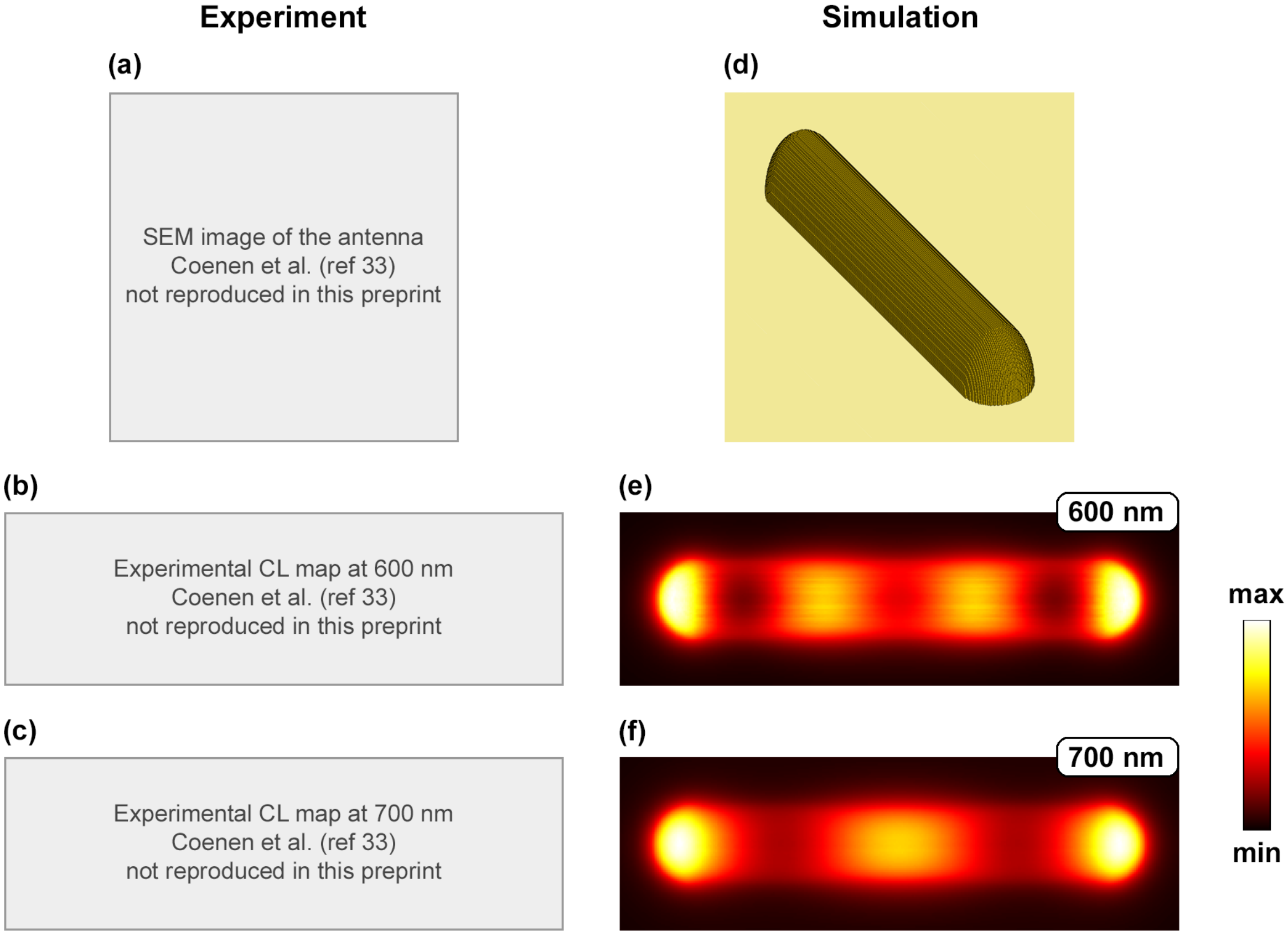

**Figure 5.** Cathodoluminescence of an Au ridge nanoantenna ($800 \times 120 \times 130$ $nm^3$) on a single-crystal Au substrate. (a) SEM image of the antenna and (b,c) experimental CL emission maps at 600 and 700 nm, published by Coenen et al.[33] (Figures 1 and 2 therein); in this preprint, panels (a–c) are shown as placeholders because permission to reproduce them is pending. (d) Simulation model: the discretized rounded half-rod on the semi-infinite Au substrate, which is accounted for analytically. (e,f) Simulated normalized CL emission maps at the same wavelengths, with the scattered signal collected over the upper hemisphere as in the experiment. All CL maps share the color scale shown at the right of the figure.

## 2.7. Scope, Advantages, and Limitations

The computational advantage of the present approach is that the number of unknowns scales only with the particle volume. For the silver nanotriangle in Figure 3, explicitly discretizing a membrane of sufficient lateral extent would increase the number of voxels by more than an order of magnitude; for the metallic half-space in Figure 5, explicit discretization is not feasible. Compared with finite-substrate simulations, the semi-infinite treatment eliminates the need for convergence tests with respect to the lateral substrate dimensions and avoids artifacts associated with lateral substrate edges. Compared with effective-medium simulations, it preserves the asymmetry of the particle–substrate environment and thus captures substrate-induced mode splitting and site-dependent redshifts, as demonstrated in Figure 4.

The current implementation also has limits, which we state explicitly. The incident and auxiliary electron fields are evaluated in the image approximation, while the voxel–voxel interaction uses the complete interface Green’s tensor; as discussed above, this primarily affects absolute peak amplitudes rather than resonance energies, and is most accurate where near-field substrate coupling dominates over far-field transition-radiation corrections. When electron trajectories pass through the particle, bulk losses and the singularity treatment are not yet fully rigorous;[24] plasmon maps for such trajectories should be interpreted as mode fingerprints rather than absolute probabilities. Finally, the substrate is assumed semi-infinite: for electron-transparent membranes this is an effective description, and the substrate refractive index used in the simulations is then an effective parameter that partially accounts for the finite membrane thickness (Methods, Section 4.5). A generalization to layered substrates of finite thickness through the corresponding multilayer Green’s tensors and image series is conceptually straightforward, but is left for future work.

# 3. Conclusions

We have developed and applied a substrate-aware DDA framework for simulating EELS and CL of particles supported by a semi-infinite planar substrate. The method keeps the particle as the only discretized object: the substrate enters through the complete interface Green’s tensor (including Sommerfeld integrals) in the voxel interactions, and through incident and auxiliary electron fields derived analytically within the image approximation for electron trajectories crossing the interface at arbitrary tilt angles.

The simulations reproduce the expected redshift of a silver nanodisk near a dielectric interface and recover the vacuum response as the particle is moved away from the substrate. For a supported silver nanotriangle, the simulations reproduce the experimental sequence of EELS plasmon maps at four resonance energies within the experimental resolution. For a gold nanotetrahedron, the method explains the experimentally observed splitting between substrate-proximal corner modes at 1.94 eV and the substrate-distal corner mode at 2.30 eV, with the mode assignment independently confirmed by EELS measurements at a tilt angle of 54° – an effect that a homogeneous effective-medium model cannot capture even qualitatively. For a gold nanoantenna on a gold substrate, CL simulations reproduce the experimental emission maps reported in the literature, demonstrating the applicability of the method to metal-on-metal systems.

These examples show that the substrate should be treated as part of the nanophotonic system rather than as a small correction. The combination of substrate-aware DDA simulations of EELS and CL with tilted-beam experiments provides a practical route to quantitative mode assignment in realistic supported nanoparticles, including fully three-dimensional shapes and absorbing supports. The framework is openly available within ADDA and ADDAwrapper, and its extension to layered substrates of finite thickness is a natural next step.

# 4. Methods

## 4.1. Nanoparticle Samples and Supports

Silver triangular nanoplates (AgTr; PVP-stabilized, nominal mean plate diameter 137 ± 26 nm, lot RRR0071) were purchased from nanoComposix (SPPH1064-1M; nanoComposix, San Diego, CA, USA) and drop-cast onto 30 nm silicon nitride membranes (EM-Tec 23-203050-25; Micro to Nano, Haarlem, The Netherlands). The particle investigated in Figure 3 has a side length of 220 nm and a thickness of 10 nm. Gold nanotetrahedra (AuTd) were provided by Indiana University and synthesized by seed-mediated growth following Wang et al.;[34,35] the particle investigated in Figure 4 has an edge length of approximately 45 nm. The AuTd samples were supported on amorphous carbon film TEM grids (S160-2, obtained via Sigma-Aldrich; nominal carbon film thickness 28–30 nm).

## 4.2. STEM-EELS Experiments

EELS spectrum images were acquired on a monochromated $Titan^3$ Themis 300 (Thermo Fisher Scientific) at CENEM (FAU Erlangen-Nürnberg) operated at 120 kV and equipped with a GIF Quantum ERS spectrometer (Gatan) with an UltraScan 1000 CCD camera. The monochromator was tuned following the optimized operation mode.[36] Spectra were recorded with an energy dispersion of 0.005 eV/channel. After per-pixel alignment, the ZLP full width at half maximum was ≈0.12 eV, which defines the practical system energy resolution. For the AgTr sample, the probe current was approximately 50 pA, and the spectrum image was recorded with a step size of 2 nm; to prevent beam-induced contamination, the sample was measured in a Gatan model 626 single-tilt liquid-nitrogen cryo-transfer holder (Gatan, Pleasanton, CA, USA). For the AuTd sample, the probe current was approximately 10 pA, and the spectrum images were recorded with a step size of 1 nm at specimen tilts of 0° and 54° using a Fischione single-tilt tomography holder. The probe currents were estimated from the total counts per spectrum recorded in vacuum, using a typical conversion factor of the CCD camera of about 10 counts per incident electron.

### 4.3. EELS Data Processing

*Ag nanotriangle.* The spectrum image was first corrected by aligning the ZLP independently at each spatial pixel using sub-pixel peak-position estimation. Each spectrum was then normalized by the integrated ZLP intensity in the −0.30 to +0.30 eV range to compensate for local thickness and current variations. The plasmon region (0.75–2.25 eV) was denoised by truncated singular value decomposition (SVD; scikit-learn), retaining 8 components. Plasmon maps were extracted without peak fitting by Gaussian-window integration at the selected mode energies of 1.03, 1.49, 1.70, and 1.98 eV, using a Gaussian energy window of 0.12 eV FWHM, equal to the energy resolution. Quantitative maps were saved as float TIFF files; publication images were generated from the same maps using identical display scaling, Gaussian spatial rendering, bicubic interpolation, and the “turbo” color scale.

*Au nanotetrahedron.* The spectrum images acquired at 0° and 54° tilt were processed jointly. As for the Ag nanotriangle, the ZLP was first aligned independently at each spatial pixel, and each spectrum was normalized by its per-pixel integrated elastic (ZLP) intensity. The plasmon region (1.5–2.7 eV) was denoised by truncated SVD (HyperSpy, retaining up to 8 components), followed by mild spatial smoothing before spectral fitting. The two plasmon modes were separated by paired peak fitting of both tilt datasets with shared resonance energies fixed at 1.94 and 2.30 eV; the model comprised the two plasmon peaks, a baseline, and an additional broad background component accounting for spectral overlap. The 1.94 eV map was obtained from the fitted peak area; the 2.30 eV map was rendered from the residual high-energy component after subtraction of the baseline, the broad component, and the lower-energy mode. Quantitative fitted maps were exported as float TIFFs; publication images were rendered with the same Gaussian spatial rendering, bicubic interpolation, and “turbo” color scale as for the Ag nanotriangle.

### 4.4. Cathodoluminescence Data

The experimental CL data for the Au ridge nanoantenna on single-crystal Au (Figure 5) were taken from Coenen et al.,[33] where the antennas were fabricated by focused-ion-beam milling of a single-crystal Au substrate and the CL emission excited by 30 keV electrons was collected by a parabolic mirror covering the upper hemisphere. The emission maps at 600 and 700 nm were provided by the authors[33] in their original resolution. Experimental and simulated CL maps are displayed with the “hot” color scale.

### 4.5. DDA Simulations

Simulations were performed with the ADDA-based DDA workflow[16,17] extended for electron-beam excitation near a planar interface, with spectra and maps generated by ADDAwrapper. The particle was discretized into cubical voxels; the substrate interaction between them was included through the complete semi-infinite-substrate Green’s tensor (image term plus Sommerfeld integrals),[17] and the incident and auxiliary electron fields were evaluated analytically in the image approximation (Supporting Information). Optical constants of Ag and Au were taken from Babar and Weaver[31] and linearly interpolated over the energy grid (for the Au nanoantenna, see below). Unless stated otherwise, maps were normalized to their maximum value for comparison with experiment.

The AgTr was modeled as a right regular triangular prism (side length 220 nm, thickness 10 nm) with a voxel size and a beam-scan step of 1 nm, on a substrate with an effective refractive index of 1.8, accounting for the finite thickness of the 30 nm $SiN_x$ membrane. The value was selected by matching the simulated resonance energies to the experimental ones and lies, as expected for modes whose fields extend beyond the membrane, between the refractive indices of vacuum and bulk silicon nitride.[37]

The AuTd was modeled as a regular tetrahedron (edge length 45 nm) with corners rounded with a radius of 6 nm, a voxel size and a beam-scan step of 0.5 nm, on a substrate with refractive index 2.55 representing the amorphous-carbon film. This value was likewise determined by matching the simulated resonance energies to the experiment and falls within the range of refractive indices reported for amorphous carbon films, which varies widely with film density.[38,39] The fact that it exceeds the effective index used for the AgTr is expected: the AgTr modes extend far beyond the thin $SiN_x$ membrane, which lowers the effective index below the bulk value, whereas the AuTd corner modes are confined on a scale comparable to the carbon film thickness, so the substrate responds approximately as bulk.

The Au nanoantenna was modeled as a rounded half-rod, 800 nm long, 120 nm wide, and 130 nm high, with a voxel size of 3 nm and a beam-scan step of one voxel, on a semi-infinite Au substrate described by the same optical constants as the particle, taken from McPeak et al.;[40] the scattered (CL) signal was integrated over the upper hemisphere, as in the experimental setup.

Electron kinetic energy, beam direction, and entry point were set to match each experiment. Perpendicular-beam plasmon maps were obtained by placing the electron beam exactly midway between the voxel centers, as in the previous implementation,[24] to avoid the beam singularity; for the tilted AuTd geometry, the trajectories were placed as close as possible to the interstitial positions between voxels. In both cases, the distance $b$ from any voxel center to the electron line was thresholded as $b \rightarrow \max(b, d/2)$, where $d$ is the voxel size. The 54° AuTd simulations used the experimental holder tilt and the corresponding projected scan coordinates.

## 5. Associated Content

**Supporting Information.** Media, electron parameters, and conventions; incomplete modified Bessel functions; the complete semi-infinite-substrate Green’s tensor with its Sommerfeld integrals; field of a fast electron in a homogeneous medium; incident and auxiliary fields for a tilted electron beam crossing the interface, including the perpendicular and parallel limits; accuracy of the image approximation and the role of transition radiation; implementation in ADDA and ADDAwrapper, including the evaluation of incomplete Bessel functions, beam placement, and singularity handling; CL spectra of the model nanodisk; simulation geometry and resonance-energy determination for the Ag nanotriangle; single-corner EELS spectra of the Au nanotetrahedron on the substrate and in vacuum; Au-on-Au CL simulation details and selection of the CL wavelengths (PDF).

## 6. Data and Code Availability

The substrate-aware EELS/CL functionality is available in the open-source code ADDA (github.com/adda-team/adda) and the Python library ADDAwrapper; the simulations reported here were performed with the code version at commit 3aa45fd of the sub branch of github.com/alkichigin/adda (https://github.com/alkichigin/adda/tree/3aa45fd); the current implementation (including the improvements described in Section S7 of the Supporting Information) is submitted to the main ADDA repository as pull request #314 (https://github.com/adda-team/adda/pull/314). The experimental EELS data and processing scripts, input geometries, simulation scripts, optical-constant tables, and the simulated spectra and maps underlying all figures are available on Zenodo at https://doi.org/10.5281/zenodo.24724693.

## 7. Author Information

**Corresponding Author.** Erdmann Spiecker – Institute of Micro- and Nanostructure Research (IMN) & Center for Nanoanalysis and Electron Microscopy (CENEM), FAU Erlangen-Nürnberg; email: erdmann.spiecker@fau.de

**Author Contributions.** A.A.K. and M.A.Y. developed the theoretical formulation. A.A.K. implemented the formulation in DDA; M.A.Y. supervised the development of ADDA. A.A.K. and M.W. performed the EELS measurements. A.A.K. carried out the data processing and the simulations. Y.W. synthesized and characterized the Au nanotetrahedra under the supervision of X.Y. B.A.Z. and E.S. acquired funding and supervised the project. All authors discussed the results and have given approval to the final version of the manuscript.

**Notes.** The authors declare no competing financial interest.

## 8. Acknowledgments

The authors thank Toon Coenen (Delmic/AMOLF) for providing the experimental cathodoluminescence plasmon maps. Part of the simulations was performed using computing resources of CRIANN (Normandy, France). The authors gratefully acknowledge financial support by the Deutsche Forschungsgemeinschaft (DFG) within the Collaborative Research Centre CRC 1411 “Design of Particulate Products” (Project-ID 416229255). Y.W. and X.Y. acknowledge financial support from the US National Science Foundation Division of Chemistry Center for Chemical Innovation Phase II Program Grant Number 2503933, for the NSF Center for Single-Entity Nanochemistry and Nanocrystal Design. X.Y. also thanks the Principal Investigator Development in Sustainability Grant from the American Chemical Society. M.A.Y. acknowledges support of the Normandy Region (Project RADDAERO).

During the preparation of this work, the authors used the generative AI tools ChatGPT (OpenAI) and Claude (Anthropic) to improve the language and readability of the manuscript. After using these tools, the authors reviewed and edited the content as needed and take full responsibility for the content of the publication.

# 10. For Table of Contents only

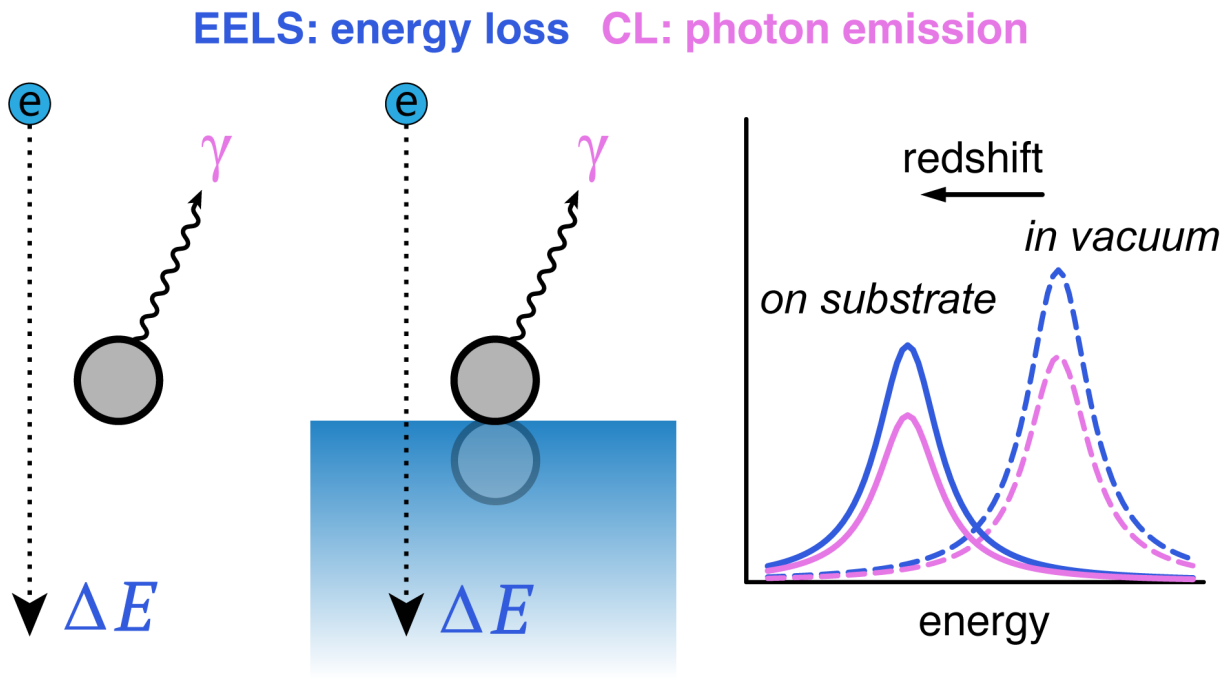

# Supporting Information for Simulating Electron Energy-Loss Spectroscopy and Cathodoluminescence for Particles on a Semi-Infinite Substrate Using the Discrete Dipole Approximation

**Alexander A. Kichigin[1], Maxim A. Yurkin[2], Mingjian Wu[1], Yi Wang[3], Xingchen Ye[3], Benjamin Apeleo Zubiri[1], Erdmann Spiecker[1*]**

*[1]Institute of Micro- and Nanostructure Research (IMN) & Center for Nanoanalysis and Electron Microscopy (CENEM), Friedrich-Alexander-Universität (FAU) Erlangen-Nürnberg, Interdisciplinary Center for Nanostructured Films (IZNF), Cauerstraße 3, 91058 Erlangen, Germany*

*[2]Université Rouen Normandie, INSA Rouen Normandie, CNRS, CORIA UMR 6614, Rouen, France*

*[3]Department of Chemistry, Indiana University, Bloomington, Indiana 47405, United States*

*Corresponding author: erdmann.spiecker@fau.de

This Supporting Information collects the theoretical and technical material supporting the main text. Section S1 introduces the two media, the electron parameters, and the conventions used throughout; Section S2 summarizes the incomplete modified Bessel functions and their properties; Section S3 gives the complete Green’s tensor of the semi-infinite substrate together with its Sommerfeld-integral representation; and Section S4 recalls the field of a fast electron in a homogeneous medium. Section S5 derives the incident field $\mathbf{E}_{\text{inc}}$ and the auxiliary field $\mathbf{E}_{\text{a}}$ for an electron crossing the planar interface at an arbitrary tilt, with the perpendicular and parallel beams as limiting cases. Section S6 examines the accuracy of the image approximation and the role of transition radiation, and Section S7 describes the implementation in ADDA and ADDAwrapper. Sections S8–S11 provide additional simulation and experimental details: the CL spectra of the model nanodisk, the silver nanotriangle, the gold nanotetrahedron, and the gold ridge nanoantenna.

## S1. Two media and electron parameters

The interface is the plane

$$z = 0, \tag{S1}$$

with medium 1 in the upper half-space $z > 0$ and medium 2 in the lower half-space $z < 0$. Their dielectric permittivities and refractive indices are:

$$\varepsilon_1 = m_1^2, \qquad \varepsilon_2 = m_2^2, \tag{S2}$$

while the corresponding wave numbers are

$$k = \frac{m_1 \omega}{c}, \qquad k_2 = \frac{m_2 \omega}{c}. \tag{S3}$$

Note that we omit index 1 for wave number of the upper medium, which is justified by its special meaning as the medium containing the scatterer. This simplifies many expressions, where $k$ is used without $k_2$. Moreover, we limit ourselves to both media being passive i.e. $0 \leq \arg m_{1,2} < \pi/2$ (and the same for $k$, $k_2$).

The reflection and transmission coefficients, used in the (static) image method for point charges, are:

$$r_{\text{st}} = \frac{\varepsilon_1 - \varepsilon_2}{\varepsilon_1 + \varepsilon_2}, \qquad t_{\text{st}} = \frac{2\varepsilon_1}{\varepsilon_1 + \varepsilon_2} = 1 + r_{\text{st}}. \tag{S4}$$

The Fourier convention is

$$\mathbf{E}(\mathbf{r}, t) = \frac{1}{2\pi} \int_{-\infty}^{\infty} \mathrm{d}\omega \, \mathbf{E}(\mathbf{r}, \omega) e^{-\mathrm{i}\omega t}, \tag{S5}$$

where the sign in the exponent corresponds to non-negative $\operatorname{Im} m_{1,2}$ assumed above.

The electron moves with speed $\mathbf{v}$ along the trajectory $\mathbf{r}_e(t) = \mathbf{r}_0 + \mathbf{v}t$ ($\mathbf{r}_0$ is the electron origin – position at $t = 0$), implying the current

$$\mathbf{J}_{\mathrm{s}}(\mathbf{r}, t) = -q\mathbf{v}\delta^{(3)}(\mathbf{r} - \mathbf{r}_0 - \mathbf{v}t), \tag{S6}$$

where $q > 0$ is the magnitude of the electron charge and $\delta^{(3)}$ is the 3D delta-function. Further we use Italic font to determine vector length, while hat – normalized unit vectors:

$$v \overset{\text{def}}{=} |\mathbf{v}|, \qquad \hat{\mathbf{v}} \overset{\text{def}}{=} \frac{\mathbf{v}}{v}. \tag{S7}$$

Using the forward transform compatible with eq (S5), we obtain

$$\mathbf{J}_s(\mathbf{r}, \omega) = \int_{-\infty}^{\infty} \mathrm{d}t \, \mathbf{J}_s(\mathbf{r}, t) e^{\mathrm{i}\omega t} = -q\mathbf{v} \int_{-\infty}^{\infty} \mathrm{d}t \, \delta^{(3)}(\mathbf{r} - \mathbf{r}_0 - \mathbf{v}t) e^{\mathrm{i}\omega t} = -q\hat{\mathbf{v}} \, \delta^{(2)}(\boldsymbol{\rho}) e^{\mathrm{i}\xi s}, \tag{S8}$$

where

$$\xi \overset{\text{def}}{=} \frac{\omega}{v}, \qquad s \overset{\text{def}}{=} \hat{\mathbf{v}} \cdot (\mathbf{r} - \mathbf{r}_0), \qquad \boldsymbol{\rho} \overset{\text{def}}{=} \left(\bar{\mathbf{I}} - \hat{\mathbf{v}} \otimes \hat{\mathbf{v}}\right) \cdot (\mathbf{r} - \mathbf{r}_0), \qquad \rho \overset{\text{def}}{=} |\boldsymbol{\rho}|, \tag{S9}$$

Thus, the source collapses onto the beam line, with longitudinal coordinate $s$ and transverse distance $\rho$ measured with respect to that line.

The physical time $t$ is used only in several equations above, isolated from the following frequency-domain analysis. Thus, let us further employ $t$ as a general integration variable, potentially in the complex plane.

We define the standard medium-1 kinematic quantities of the electron, as in [S1]

$$\beta_1 \overset{\text{def}}{=} \frac{m_1 v}{c}, \quad \gamma_1 \overset{\text{def}}{=} \left(\frac{1}{1 - \beta_1^2}\right)^{1/2}, \quad k_{\mathrm{t}} \overset{\text{def}}{=} \frac{\omega}{\gamma_1 v} = \frac{\xi}{\gamma_1} = \frac{k}{\beta_1 \gamma_1}, \tag{S10}$$

where the specific expression for the Lorentz factor $\gamma_1$ satisfies all physical constraints, assuming the principal branch of the square root. Specifically, $\gamma_1 = 1$ for $\beta_1 = 0$ and is analytic for $\beta_1$ inside the first quadrant of the complex plane including the real line (corresponding to the passive-medium assumption), apart from the singularity at $\beta_1 = 1$. $k_{\mathrm{t}}$ is the transverse wave number of the electron field (in contrast to longitudinal $\xi$), satisfying $-\pi/2 \leq \arg k_{\mathrm{t}} \leq 0$.

We will further need the complex parameter $w$ such that

$$\coth w = \beta_1, \tag{S11}$$

where the branch for $\operatorname{arcoth}$ is chosen to be the one continuous from $\beta_1 > 1$ (where $w > 0$) in the upper half-plane around $\beta_1 = 1$. In other words,

$$w \overset{\text{def}}{=} -\frac{1}{2} \ln\left(\frac{\beta_1 - 1}{\beta_1 + 1}\right). \tag{S12}$$

Then for $\beta_1 < 1$ (including the case of $m_1 = 1$) it holds that $\operatorname{arcoth} \beta_1 = \operatorname{artanh} \beta_1 - \mathrm{i}\pi/2$ and $\operatorname{Im} w = -\pi/2$. For any passive medium $-\pi/2 \leq \operatorname{Im} w \leq 0$. Importantly, this choice of branch implies:

$$\sinh w = -\mathrm{i}\gamma_1, \qquad \cosh w = -\mathrm{i}\beta_1\gamma_1, \tag{S13}$$

$$\forall t \in \mathbb{C}: \; k \cosh t - \xi \sinh t = \mathrm{i}k_{\mathrm{t}} \cosh(t - w), \tag{S14}$$

$$|\arg k_{\mathrm{t}} \pm \operatorname{Im} w| = \left|\arg(\beta_1 \pm 1) - \frac{\pi}{2}\right| \leq \frac{\pi}{2}. \tag{S15}$$

The equality in eq (S15) is obtained only if $\beta_1$ is real. In the following, we assume that $\beta_1 \neq 1$, since otherwise:

$$w \xrightarrow[\beta_1 \to 1]{} \infty - \frac{\mathrm{i}}{2} \arg(\beta_1 - 1), \tag{S16}$$

requiring special considerations of order of limits in any asymptotic analysis [S1].

## S2. Incomplete modified Bessel functions

The incomplete modified Bessel functions are defined following Jones [S2,S3]:

$$K_\nu(\zeta, \eta) \overset{\text{def}}{=} K_\nu(\zeta) - J(\zeta, \nu, \eta), \qquad J(\zeta, \nu, \eta) \overset{\text{def}}{=} \int_0^\eta \mathrm{d}t \, e^{-\zeta \cosh t} \cosh(\nu t), \tag{S17}$$

with the properties used throughout:

$$\begin{gathered} K_\nu(\zeta, 0) = K_\nu(\zeta), \qquad K_\nu(\zeta, \eta) + K_\nu(\zeta, -\eta) = 2K_\nu(\zeta), \\ \frac{\partial K_0(\zeta, \eta)}{\partial \zeta} = -K_1(\zeta, \eta), \qquad \frac{\partial K_0}{\partial \eta} = -e^{-\zeta \cosh \eta}, \qquad K_\nu^*(\zeta, \eta) = K_\nu(\zeta^*, \eta^*). \end{gathered} \tag{S18}$$

Here * denotes complex conjugation and the arguments are renamed from the standard $z$, $w$ not to conflict with the rest of the theory. While the definition of eq (S17) is valid for any arguments, the meaning of *incomplete* becomes apparent from the representation

$$K_\nu(\zeta, \eta) = \int_\eta^{\infty + \mathrm{i}\sigma} \mathrm{d}t \, e^{-\zeta \cosh t} \cosh(\nu t), \tag{S19}$$

which is valid under the condition (eq 5.2 of [S2]):

$$|\arg \zeta + \sigma| < \pi/2. \tag{S20}$$

Moreover, for $\nu = 0$ the integral representation can be continued to the boundary $|\arg \zeta + \sigma| = \pi/2$, since the integral remains conditionally convergent (in more details, this extension is discussed for $K_0(\zeta)$ in Section S3 of [S1]). Thus, we can rewrite it as:

$$K_0(\zeta, \eta) = \int_0^\infty \mathrm{d}t \, e^{-\zeta \cosh(t+\eta)} = \int_{-\infty}^0 \mathrm{d}t \, e^{-\zeta \cosh(t-\eta)}, \qquad |\arg \zeta + \operatorname{Im} \eta| \leq \pi/2, \tag{S21}$$

where the second integral is obtained by inverting the sign of $t$.

Let us further discuss the behavior and calculation of incomplete Bessel functions for various ranges of parameters. First, $J(\zeta, \nu, \eta)$ satisfies the following series for fixed $\nu$, $\eta$ (eq (6.1) of [S2]),

$$J(\zeta, \nu, \eta) = \sum_{n=0}^{\infty} \left(-\frac{\zeta}{2}\right)^n \sum_{m=0}^{n} \frac{\sinh[(\nu + n - 2m)\eta]}{m!\,(n-m)!\,(\nu + n - 2m)}, \tag{S22}$$

which has infinite radius of convergence, but is inefficient (converges slowly) and subject to overflows for large $\zeta$ and/or $\eta$. In the latter case, the convergence is governed by the magnitude of $\zeta e^\eta/2$. Eq (S22) implies that

$$J(\zeta, \nu, \eta) \xrightarrow[\zeta \to 0]{} \frac{\sinh \nu\eta}{\nu}, \tag{S23}$$

where the result for $\nu = 0$ should be understood in the limiting sense (i.e., equal to $\eta$). Note also that regularity of $J(\zeta, \nu, \eta)$ in this limit does not imply regularity of $K_\nu(\zeta, \eta)$. Instead, the latter has the same singularity as $K_\nu(\zeta)$: $\ln \zeta$ for $\nu = 0$ and $\zeta^{-\nu}$ for $\nu > 0$.

In the limit $\eta \to 0$ eq (S22) converges uniformly to:

$$J(\zeta, \nu, \eta) \xrightarrow[\eta \to 0]{} \eta e^{-\zeta}, \tag{S24}$$

but a faster converging series can be built in powers of $\zeta(\cosh \eta - 1) \sim \zeta\eta^2/2$ starting from the original eq (S17). Such approach is especially recommended for large $\zeta$ and $\zeta\eta^2 \lesssim 1$, but this case does not appear in this paper. Thus, we leave this improvement for future work.

For large $\zeta$, we have the following asymptotic expansion (eq (3.6) of [S3])

$$K_\nu(\zeta,\eta) \sim e^{-\zeta \cosh \eta} \sum_{n=0} \frac{n!\, b_n(\nu,\eta)}{\zeta^{n+1}}, \qquad \mathrm{Re}\,\eta > 0. \tag{S25}$$

where the first several coefficients are:

$$\begin{gathered} b_0(\nu,\eta) = \frac{\cosh \nu\eta}{\sinh \eta}, \qquad b_1(\nu,\eta) = \frac{\nu \sinh \nu\eta - \cosh \nu\eta \coth \eta}{\sinh^2 \eta}, \\ b_2(\nu,\eta) = \frac{(\nu^2 + 2 + 3 \sinh^{-2} \eta) \cosh \nu\eta - 3\nu \sinh \nu\eta \coth \eta}{2 \sinh^3 \eta}. \end{gathered} \tag{S26}$$

The expansion is valid, among many possible combinations, for $|\arg \zeta| < \pi/2$ and $|\mathrm{Im}\,\eta| < \pi$ or for $-\pi < \arg \zeta < 0$ and $-\pi/2 < \mathrm{Im}\,\eta < 3\pi/2$, which cover all the cases below. An extension to the case of $\mathrm{Re}\,\eta < 0$ is obtained from eq (S18).

Convergence of eq (S25) deteriorates for small $\zeta\eta^2$ (implying small $\eta$), since then $b_n(\nu,\eta) = \mathcal{O}(\eta^{-(2n+1)})$, but that is exactly the case where eq (S22) and (S24) work well. This happens due to the origin being the saddle-point of the integral. Thus, an alternative option is to use eq (5.11) of [S3] – a uniform asymptotic expansion accounting for this saddle-point contribution.

By contrast, for large $\eta$ we have:

$$b_n(\nu,\eta) \underset{\nu \geq 0}{=} \begin{cases} \mathcal{O}(e^{-(n+1+\nu)\eta}), & \nu \in \mathbb{N} \text{ and } \nu \leq n, \\ \mathcal{O}(e^{-(n+1-\nu)\eta}), & \text{otherwise.} \end{cases} \tag{S27}$$

where the special case is due to the dominant (lower-row) contribution being proportional to $(\nu - 1) \dots (\nu - n)$, which vanish in this case. We have verified eq (S27) numerically for $\nu \leq 3$, but only $\nu = 1$ is relevant for this paper. Importantly, each subsequent term is smaller by a factor $\mathcal{O}(\zeta e^\eta)$, while the jump at $n = \nu$ only makes it better. Thus, eq (S25) converges fast when $\zeta e^\eta \gg 1$ even for not large $\zeta$.

The missing part is the behavior for large $\eta$ and small $\zeta$. To derive it, we start with representation of eq (S21) for $K_0$ and define:

$$x \overset{\text{def}}{=} \zeta e^\eta / 2, \qquad b \overset{\text{def}}{=} \zeta^2 / 4, \qquad \tau = x e^t, \tag{S28}$$

which leads to

$$K_0(\zeta,\eta) = \int_x^\infty \mathrm{d}\tau \frac{e^{-\tau - b/\tau}}{\tau} = \Gamma(0, x; b), \qquad |\arg x| < \pi \tag{S29}$$

where $\Gamma(\alpha, x; b)$ is generalized incomplete gamma function [S4]. More specifically, the transformation leads to integral over the ray to $e^{i \arg x}\infty$, but the limit can be replaced by $\infty$ due to the integral being exponentially convergent at infinity when $|\arg x| < \pi/2$. Moreover, the resulting integral is analytic for at least $|\arg x| < \pi$ (assuming that the integration contour neither crosses nor winds around the origin), the same is true for $K_0(\zeta,\eta)$. This justifies the condition for $\arg x$ specified in eq (S29), while wider ranges require separate consideration. The condition in eq (S21) corresponds to $|\arg x| \leq \pi/2$, which will be sufficient for us in the following.

The function $\Gamma$ can be expanded in terms of standard incomplete gamma functions or generalized exponential integral $E_n(x)$, using eq (66) of [S4]:

$$\Gamma(\nu, x; b) = x^\nu \sum_{n=0}^\infty \frac{(-b/x)^n}{n!} E_{n+1-\nu}(x), \tag{S30}$$

The convergence rate of eq (S30) depends on the magnitude of $b/x = \zeta e^{-\eta}/2$. It is comparable to that of eq (S22) for $\eta \lesssim 1$, but progressively improves with increasing $\eta$. Specifically, we can take the limit $\eta, x \to \infty$, i.e., $|b| \geq \text{const}$ or decreases only moderately with increasing $\eta$, such that $\zeta e^\eta \to \infty$. Then orders up to $\mathcal{O}(b/x)$ contribute to the sum, which is $\ll x$ in this limit. Thus, $E_n(x) \sim e^{-x}/x$ and

$$x \to \infty\colon \Gamma(\nu, x; b) \sim x^{\nu-1} e^{-x-b/x}. \tag{S31}$$

There exists another series with convergence rate governed by $b/x^2 = e^{-2\eta}$ – eq (4.1) of [S5], but we do not consider it here.

Extension to other orders can be obtained through:

$$K_\nu(\zeta, \eta) = \frac{1}{2}\left[b^{-\nu/2}\Gamma(\nu, x; b) + b^{\nu/2}\Gamma(-\nu, x; b)\right], \qquad |\arg x| < \pi, \tag{S32}$$

derived from the same integral representation [eq (S19)] with further analytic continuation. Using again eq (S30), we obtain the following general representation:

$$K_\nu(\zeta, \eta) = \sum_{n=0}^{\infty} \frac{(-\zeta e^{-\eta}/2)^n}{n!\,2} \left[e^{\nu\eta} E_{n+1-\nu}\left(\frac{\zeta e^{\eta}}{2}\right) + e^{-\nu\eta} E_{n+1+\nu}\left(\frac{\zeta e^{\eta}}{2}\right)\right], \tag{S33}$$

which is efficient for not very large $\zeta e^{-\eta}$. In general, increasing $\eta$ for fixed $\zeta$ leads to double acceleration: fewer required terms of the series and fewer terms in asymptotic evaluation of $E_n(x)$ (if $\zeta$ is not very small). The corresponding limiting expression can also be obtained directly from eqs (S31), (S32):

$$\zeta e^{\eta} \to \infty\colon\; K_\nu(\zeta, \eta) \sim \frac{2\cosh \nu\eta}{\zeta e^{\eta}} e^{-\zeta \cosh \eta}, \tag{S34}$$

which agrees with the first term in eq (S25), as expected.

Next, let us take the limit $\zeta e^{-\eta} \to 0$ of eq (S33) assuming $\operatorname{Re} \eta \geq 0$ and bounded $\zeta$. This includes both the above limit $\operatorname{Re} \eta \to \infty$ for fixed $\zeta$ and limit of $\zeta \to 0$ for any $\eta$ (including increasing one). First, we neglect the second exponential integral inside the sum for $n > 0$ since $|E_m(x)| \leq 1/(m-1)$ for $\operatorname{Re} x \geq 0$ and $m > 1$. This immediately leads to:

$$K_0(\zeta, \eta) \xrightarrow[\zeta e^{-\eta} \to 0]{} E_1\left(\frac{\zeta e^{\eta}}{2}\right). \tag{S35}$$

Moreover, for $\nu \geq 1$ the contribution from the second integral can be simplified using eq (8.19.7) of [S6]:

$$e^{-\nu\eta} E_{\nu+1}\left(\frac{\zeta e^{\eta}}{2}\right) \xrightarrow[\zeta e^{-\eta} \to 0]{} \frac{e^{-\nu\eta} e^{-\zeta e^{\eta}/2}}{(\nu-1)!}, \quad \nu \geq 1. \tag{S36}$$

where other terms can be neglected due to additional damping of $e^{-\nu\eta}$.

Second, the first exponential integral inside the sum has order $\leq 1$ for small $n$ and is unbounded for $x \to 0$. Specifically, $E_1(x) \sim -\ln x$, but its contribution is neglected (for $n = \nu$), since

$$\zeta E_1(\zeta e^{\eta}/2) = \sqrt{\zeta e^{-\eta}}\left[\sqrt{\zeta e^{\eta}}\, E_1(\zeta e^{\eta}/2)\right] \xrightarrow[\zeta e^{-\eta} \to 0]{} 0, \tag{S37}$$

where the expression inside square brackets is bounded. Non-positive integer orders of exponential integral have closed-form expression (eq (8.4.8) of [S6]):

$$E_{-m}(x) = \frac{m!\, e^{-x}}{x^{m+1}} \sum_{k=0}^{m} \frac{x^k}{k!}, \qquad m \geq 0. \tag{S38}$$

Summing the first integral up to $n = \nu - 1$ and adding eq (S36), we obtain:

$$\begin{gathered} K_\nu(\zeta, \eta) \xrightarrow[\zeta e^{-\eta} \to 0]{} \frac{e^{-\zeta e^{\eta}/2}}{2} \left[\frac{e^{-\nu\eta}}{(\nu-1)!} + \sum_{n=0}^{\nu-1} (-1)^n \frac{(\nu-n-1)!}{n!} \left(\frac{\zeta}{2}\right)^{2n-\nu} \sum_{k=0}^{\nu-n-1} \frac{(\zeta e^{\eta}/2)^k}{k!}\right], \\ \nu \geq 1, \end{gathered} \tag{S39}$$

where the terms in the sum for $n > \nu/2$ vanish if $\zeta e^{\eta}$ is bounded. Moreover, the term for $n = 0$ is dominant with respect to all other terms and is equivalent to eq (S34) when $\zeta$ is fixed. Let us also explicitly write the uniform limit for $\nu = 1$:

$$K_1(\zeta,\eta) \xrightarrow[\zeta e^{-\eta}\to 0]{} e^{-\zeta e^{\eta}/2} \left(\frac{1}{\zeta} + \frac{e^{-\eta}}{2}\right). \tag{S40}$$

## S3. Green’s tensors in the presence of the interface

For both points in the upper half-space the interaction tensor in the volume integral equation (eq 1 of the main text) is $(\overline{\mathbf{G}} + \overline{\mathbf{R}})$, where the free-space dyadic Green’s tensor in medium 1 is

$$\overline{\mathbf{G}}(\mathbf{r},\mathbf{r}') = \left(\overline{\mathbf{I}} + \frac{\nabla \otimes \nabla}{k^2}\right) \frac{\exp(\mathrm{i}k|\mathbf{r}-\mathbf{r}'|)}{4\pi|\mathbf{r}-\mathbf{r}'|}. \tag{S41}$$

The reflected tensor is used in the complete form [S7,S8],

$$\overline{\mathbf{R}}(\boldsymbol{\rho},Z) = \frac{k}{4\pi}\left[\frac{\boldsymbol{\rho}\otimes\boldsymbol{\rho}}{\rho^2}\left(I_\rho^{\mathrm{H}} + I_\varphi^{\mathrm{H}}\right) - \left(\overline{\mathbf{I}} - \overline{\mathbf{I}}_z\right)I_\varphi^{\mathrm{H}} + \frac{\boldsymbol{\rho}\otimes\mathbf{e}_z - \mathbf{e}_z\otimes\boldsymbol{\rho}}{\rho} I_\rho^{\mathrm{V}} + \overline{\mathbf{I}}_z I_z^{\mathrm{V}}\right] + \overline{\mathbf{R}}_{\mathrm{im}}(\boldsymbol{\rho},Z), \tag{S42}$$

where $\boldsymbol{\rho} \overset{\mathrm{def}}{=} (x-x', y-y')$, $Z \overset{\mathrm{def}}{=} z + z'$, the image term is

$$\overline{\mathbf{R}}_{\mathrm{im}}(\mathbf{r},\mathbf{r}') \overset{\mathrm{def}}{=} r_{\mathrm{st}}\, \overline{\mathbf{G}}(\rho,Z)\left(\overline{\mathbf{I}} - 2\overline{\mathbf{I}}_z\right), \tag{S43}$$

and $\overline{\mathbf{I}}_z \overset{\mathrm{def}}{=} \mathbf{e}_z \otimes \mathbf{e}_z$ is the projector on the $z$-axis. This definition of transverse coordinate $\boldsymbol{\rho}$ is used only in this section (and Section S7) and should not be confused with the definition of eq (S9) used everywhere else.

The dimensionless scalars $I_\rho^{\mathrm{V}}, I_z^{\mathrm{V}}, I_\rho^{\mathrm{H}}, I_\varphi^{\mathrm{H}}$ are Sommerfeld integrals:

$$\begin{gathered}
I_\rho^{\mathrm{V}} \overset{\mathrm{def}}{=} \frac{\varepsilon_2}{\varepsilon_1 k}\frac{\partial^2 \mathcal{V}}{\partial\rho\,\partial Z}, \quad I_z^{\mathrm{V}} \overset{\mathrm{def}}{=} \frac{\varepsilon_2}{\varepsilon_1 k}\left(\frac{\partial^2}{\partial Z^2} + k^2\right)\mathcal{V}, \\
I_\rho^{\mathrm{H}} \overset{\mathrm{def}}{=} \frac{1}{k}\left(\frac{\partial^2 \mathcal{V}}{\partial\rho^2} + \mathcal{U}\right), \quad I_\varphi^{\mathrm{H}} \overset{\mathrm{def}}{=} -\frac{1}{k}\left(\frac{1}{\rho}\frac{\partial \mathcal{V}}{\partial\rho} + \mathcal{U}\right),
\end{gathered} \tag{S44}$$

defined in terms of the following basic ones:

$$\mathcal{V} \overset{\mathrm{def}}{=} 2\int_0^\infty \mathrm{d}\lambda \left[\frac{1}{k_2^2\gamma_+ + k^2\gamma_-} - \frac{1}{\gamma_+(k^2 + k_2^2)}\right] e^{-\gamma_+ Z} J_0(\lambda\rho)\,\lambda, \tag{S45}$$

$$\mathcal{U} \overset{\mathrm{def}}{=} 2\int_0^\infty \mathrm{d}\lambda \left[\frac{1}{\gamma_+ + \gamma_-} - \frac{k^2}{\gamma_+(k^2 + k_2^2)}\right] e^{-\gamma_+ Z} J_0(\lambda\rho)\,\lambda, \tag{S46}$$

with $\gamma_+ \overset{\mathrm{def}}{=} (\lambda^2 - k^2)^{1/2}$ and $\gamma_- \overset{\mathrm{def}}{=} (\lambda^2 - k_2^2)^{1/2}$, while the branch is defined by $\gamma_\pm \to \lambda$ for $\lambda \to \infty$ and analytic continuation inside the fourth quadrant of the complex plane (excluding $k$ or $k_2$, if they are real). This implies $\gamma_+ \to -\mathrm{i}k$ and $\gamma_- \to -\mathrm{i}k_2$ as $\lambda \to 0$. Here we follow the definitions of [S8] with interchange of indices 1, 2 for the media, using $\mathcal{U}$ and $\mathcal{V}$ instead of $U'_{22}$ and $V'_{22}$, respectively, and dividing the final integrals $I$ by $k^3$ to make them dimensionless. Also, we use subscripts $\pm$ for $\gamma$ not to confuse them with the Lorentz factors.

These integrals are evaluated numerically inside ADDA’s surface mode with the algorithms described in ref S7. Thus, the voxel–voxel interaction (which determines the self-consistent particle response and the resonance positions) is treated rigorously, with no image approximation involved.

The transmission tensor $\overline{\mathbf{T}}(\mathbf{r},\mathbf{r}')$ describes the field in the upper half-space produced by sources in the lower half-space. Since the particle lies entirely above the interface, $\overline{\mathbf{T}}$ does not contribute to the discretized volume integral equation; however, its image approximation

$$\overline{\mathbf{T}}_{\mathrm{im}}(\mathbf{r},\mathbf{r}') = t_{\mathrm{st}}\, \overline{\mathbf{G}}(\mathbf{r},\mathbf{r}') \tag{S47}$$

is needed for the electron field, whose trajectory extends into the substrate (Section S5). The coefficients in eqs S43 and S47 are exactly those as in eq (S4).

A subtlety concerns reciprocity. Expression S47, combining the electrostatic image coefficient with the full (dynamic) tensor $\overline{\mathbf{G}}$, is, strictly speaking, not reciprocal: the analogous expression with $\mathbf{r}$ and $\mathbf{r}'$ interchanged would involve the Green’s tensor inside the second medium (with wavenumber $k_2$). In the derivation of the auxiliary-field expression (Section S5), we therefore use the reciprocity of the exact tensor $\overline{\mathbf{T}}(\mathbf{r}, \mathbf{r}')$ (which always holds) first, and only afterwards replace it by the approximation S47. In this way, the approximate expressions preserve reciprocity even where the accuracy of the approximation itself degrades.

## S4. Homogeneous-medium field

It is instructive to first consider an infinite electron trajectory in the homogeneous medium. The corresponding incident field generated is

$$\mathbf{E}_{\text{inc}}(\mathbf{r}) = \mathrm{i}\omega\mu_0 \lim_{V_0 \to 0} \int_{V_{\text{s}} \backslash V_0} \mathrm{d}^3\mathbf{r}' \overline{\mathbf{G}}(\mathbf{r}, \mathbf{r}') \cdot \mathbf{J}_{\text{s}}(\mathbf{r}') - \mathrm{i}\frac{\mathbf{J}_{\text{s}}(\mathbf{r})}{3\omega\varepsilon_1}, \tag{S48}$$

where $\overline{\mathbf{G}}(\mathbf{r}, \mathbf{r}')$ is defined by eq (S41), $V_{\text{s}}$ is the volume enclosing the sources, and the exclusion of the singularity in the volume $V_0$ (an infinitesimal volume around $\mathbf{r}$) makes the expression valid in the whole $\mathbb{R}^3$. In this work, we generally assume that the sources are outside of the particle volume $V_{\text{int}}$: $V_{\text{s}} \cap V_{\text{int}} = \emptyset$, and thus $\rho > 0$. The trajectories that violate this assumption are handled by the singularity regularization described in Section S7.

Under the same regularity condition, gradients inside $\overline{\mathbf{G}}$ can be interchanged with the integral. The remaining scalar integral reduces to that for a line, collapsing the transverse delta function in eq (S8):

$$\int_{V_{\text{s}}} \mathrm{d}^3\mathbf{r}' \frac{e^{\mathrm{i}k|\mathbf{r}-\mathbf{r}'|}}{|\mathbf{r}-\mathbf{r}'|} \delta^{(2)}(\boldsymbol{\rho}') e^{\mathrm{i}\xi s'} = I_0(\rho, s) \overset{\text{def}}{=} \int_{-\infty}^{\infty} \mathrm{d}s' \frac{e^{\mathrm{i}k\sqrt{\rho^2+(s-s')^2}} e^{\mathrm{i}\xi s'}}{\sqrt{\rho^2 + (s-s')^2}}, \tag{S49}$$

where $s'$ and $\boldsymbol{\rho}'$ are given by eq (S9) with $\mathbf{r}$ replaced by $\mathbf{r}'$, and $\mathrm{d}^3\mathbf{r}' = \mathrm{d}^2\boldsymbol{\rho}'\mathrm{d}s'$. Combining a shift with hyperbolic substitution, i.e. $s - s' = \rho \sinh t$, leads to

$$I_0(\rho, s) = e^{\mathrm{i}\xi s} \int_{-\infty}^{\infty} \mathrm{d}t \; e^{\mathrm{i}\rho(k \cosh t - \xi \sinh t)}. \tag{S50}$$

The argument in brackets is further transformed using eq (S14), then we split integral at 0 and represent both parts using eq (S21) and condition (S15):

$$I_0(\rho, s) = e^{\mathrm{i}\xi s}[K_0(k_{\text{t}}\rho, w) + K_0(k_{\text{t}}\rho, -w)] = 2e^{\mathrm{i}\xi s}K_0(k_{\text{t}}\rho). \tag{S51}$$

Let us generalize this definition to arbitrary order:

$$I_\nu(\rho, s) \overset{\text{def}}{=} 2e^{\mathrm{i}\xi s}K_\nu(k_{\text{t}}\rho), \tag{S52}$$

and note that two-argument function $I_\nu$ should not be confused with single-argument modified Bessel function used in Section S2.

Applying the dyadic operator and collecting constant factors yields the homogeneous full-line field

$$\mathbf{E}_{\text{full}}(\mathbf{r}) = -\frac{\mathrm{i}q\omega\mu_0}{4\pi} \left( \overline{\mathbf{I}} + \frac{\nabla \otimes \nabla}{k^2} \right) \cdot \hat{\mathbf{v}} I_0(\rho, s) = -\frac{q\omega\mu_0}{4\pi\beta_1^2\gamma_1} \mathbf{F}_0(\mathbf{r} - \mathbf{r}_0, \mathbf{v}), \tag{S53}$$

where we used eq (S18), the gradient representation valid for any axisymmetric function

$$\nabla \otimes \nabla \cdot \hat{\mathbf{v}} f(\rho, s) = \left( \hat{\mathbf{v}} \frac{\partial}{\partial \mathrm{s}} + \hat{\boldsymbol{\rho}} \frac{\partial}{\partial \rho} \right) \frac{\partial f(\rho, s)}{\partial \mathrm{s}}, \tag{S54}$$

and introduced

$$\mathbf{F}_0(\mathbf{r} - \mathbf{r}_0, \mathbf{v}) \overset{\text{def}}{=} I_1(\rho, s)\hat{\boldsymbol{\rho}} - \frac{\mathrm{i}}{\gamma_1} I_0(\rho, s)\hat{\mathbf{v}} = 2e^{\mathrm{i}\xi s} \left[ K_1(k_{\text{t}}\rho)\hat{\boldsymbol{\rho}} - \frac{\mathrm{i}}{\gamma_1} K_0(k_{\text{t}}\rho)\hat{\mathbf{v}} \right]. \tag{S55}$$

The auxiliary full-line field is obtained by conjugating $\mathbf{J}_s(\mathbf{r}, \omega)$ in the beginning of the derivation. That is equivalent to inverting both $q$ and $\hat{\mathbf{v}}$ (and, hence, $s$), corresponding to a positron flying in the opposite direction, which can also be done directly in the final expression. The result is

$$\mathbf{E}_{\mathrm{a,full}}(\mathbf{r}) = \frac{q\omega\mu_0}{4\pi\beta_1^2\gamma_1}\mathbf{F}_0(\mathbf{r} - \mathbf{r}_0, -\mathbf{v}) = e^{-2\mathrm{i}\xi s}\left(2\hat{\mathbf{v}} \otimes \hat{\mathbf{v}} - \overline{\mathbf{I}}\right)\mathbf{E}_{\mathrm{full}}(\mathbf{r}), \tag{S56}$$

where the dyadic operator inverts the signs of transverse components. The obtained eqs (S53) and (S56) agree with specific case of $\hat{\mathbf{v}} = \mathbf{e}_z$ considered in [S1], but the derivation route is a bit more general.

Before continuing, let us also recall [S1] that for non-absorbing medium with relatively small real $m_1$ ($\beta_1 < 1$), we have real $\gamma_1$ and $k_{\mathrm{t}}$, implying $I_\nu^*(\rho, s) = I_\nu(\rho, -s)$ and

$$\mathbf{E}_{\mathrm{a,full}}(\mathbf{r}) = -\mathbf{E}_{\mathrm{full}}^*(\mathbf{r}). \tag{S57}$$

This corresponds to the equality of $W_{\mathrm{enh}}$ (eq (3) of the main paper) and the extinction power $W_{\mathrm{ext}}$, which in turn is related to zero losses of the electron if no scatterer is present. The latter can be contrasted to the case $\beta_1 > 1$ (making $\gamma_1$ and $k_{\mathrm{t}}$ imaginary), where Cherenkov radiation is present and eq (S57) no longer holds [S1].

## S5. Electron fields near a planar interface

### S5.1 Decomposition into half-line trajectories

We start deriving the electron field above the plane interface. The latter does not affect the electron trajectory itself, but changes the Green’s tensors that need to be applied at each part of this trajectory (see Section S3). The field in the upper half-space is obtained by combining contributions from three half-lines shown in Figure S1 (assuming $\sigma_z \stackrel{\text{def}}{=} \operatorname{sgn} v_z < 0$):

I. the real beam contribution – $\overline{\mathbf{G}}$ acting on the upper trajectory ($z \geq 0$).

II. the reflected contribution – $\overline{\mathbf{R}}_{\mathrm{im}}$ acting on electron with $z \geq 0$, which is (up to a simple transformation) equivalent to $\overline{\mathbf{G}}$ acting on the image trajectory with $z \leq 0$

III. the transmission contribution – $\overline{\mathbf{T}}_{\mathrm{im}}$ (i.e., $\overline{\mathbf{G}}$ with prefactor) acting on the lower trajectory ($z \leq 0$).

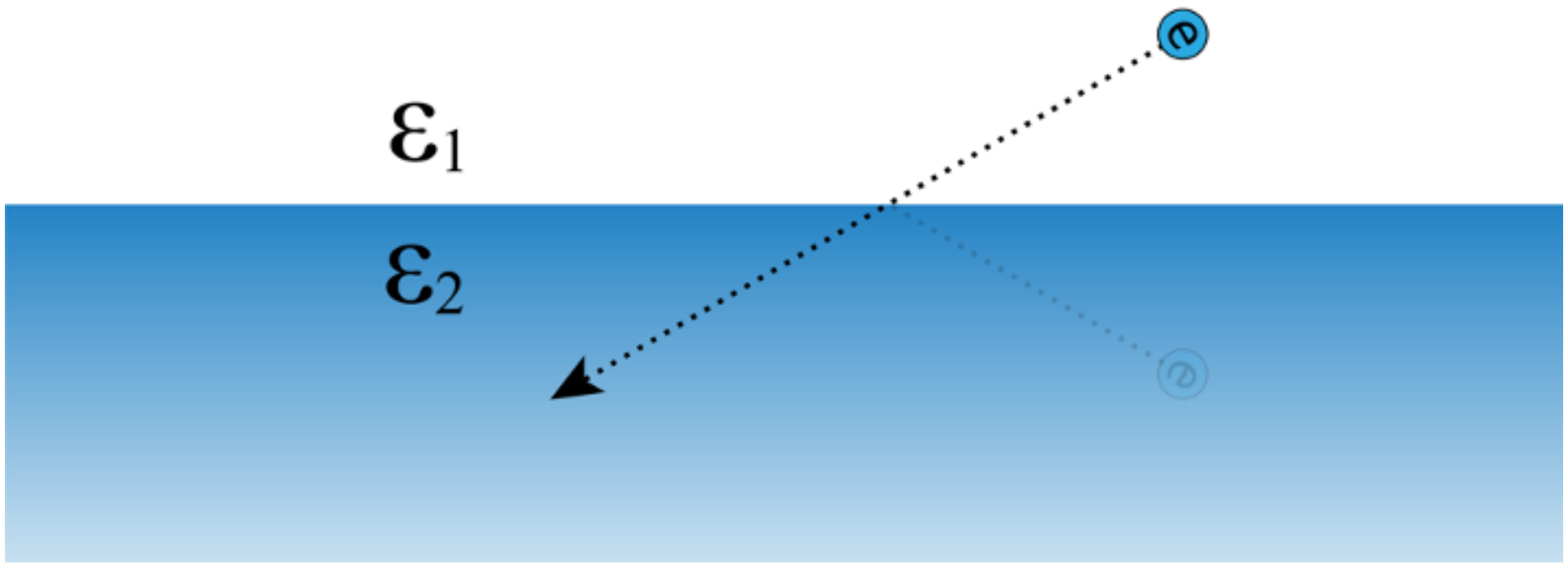

**Figure S1.** Visualization of the beam components: the real trajectory crosses from medium 1 into medium 2; the faded electron marks the reflected image trajectory used in the image method.

This decomposition naturally leads to half-line integrals and therefore to incomplete modified Bessel functions, the same as encountered in eq (S51), but for convenience of interpretation we separate the contribution III into that of $\overline{\mathbf{G}}$ and $r_{\mathrm{st}}\,\overline{\mathbf{G}}$, the first of which is added to the contribution I completing the full line, i.e., eq (S53). The remaining contribution from $r_{\mathrm{st}}\,\overline{\mathbf{G}}$ is further denoted as the transmission correction. In total, we have:

$$\mathbf{E}_{\mathrm{inc}}(\mathbf{r}) = \mathbf{E}_{\mathrm{full}}(\mathbf{r}) + \mathbf{E}_{\mathrm{sub}}(\mathbf{r}), \qquad \mathbf{E}_{\mathrm{sub}}(\mathbf{r}) \stackrel{\text{def}}{=} r_{\mathrm{st}}[\mathbf{E}_{\mathrm{tr}}(\mathbf{r}) + \mathbf{E}_{\mathrm{ref}}(\mathbf{r})], \tag{S58}$$

where $\mathbf{E}_{\mathrm{tr}}(\mathbf{r})$ and $\mathbf{E}_{\mathrm{ref}}(\mathbf{r})$ are the transmission correction and reflection contribution, respectively, without the reflection coefficient. As we will see further, they are direct half-line analogues of $\mathbf{E}_{\mathrm{full}}(\mathbf{r})$. $\mathbf{E}_{\mathrm{sub}}(\mathbf{r})$ is the total correction due to substrate – it is proportional to $r_{\mathrm{st}}$ and, thus, vanishes with it, e.g., when $m_2 \rightarrow m_1$. Obviously, the same decomposition is valid for the auxiliary field:

$$\mathbf{E}_{\mathrm{a}}(\mathbf{r}) = \mathbf{E}_{\mathrm{a,full}}(\mathbf{r}) + \mathbf{E}_{\mathrm{a,sub}}(\mathbf{r}), \qquad \mathbf{E}_{\mathrm{a,sub}}(\mathbf{r}) \overset{\mathrm{def}}{=} r_{\mathrm{st}}\left[\mathbf{E}_{\mathrm{a,tr}}(\mathbf{r}) + \mathbf{E}_{\mathrm{a,ref}}(\mathbf{r})\right]. \tag{S59}$$

The crossing point at the interface is defined as:

$$\mathbf{r}_{\mathrm{c}} = \mathbf{r}_0 + \hat{\mathbf{v}}p, \qquad p \overset{\mathrm{def}}{=} -z_0/\hat{v}_z, \qquad |p| = |\mathbf{r}_{\mathrm{c}} - \mathbf{r}_0|, \qquad z_0 \overset{\mathrm{def}}{=} r_{0,z}. \tag{S60}$$

We decompose the distance from $\mathbf{r}$ to this point into longitudinal and transverse components:

$$\mathbf{R}_{\mathrm{c}} \overset{\mathrm{def}}{=} \mathbf{r} - \mathbf{r}_{\mathrm{c}}, \qquad s_{\mathrm{c}} \overset{\mathrm{def}}{=} \hat{\mathbf{v}} \cdot \mathbf{R}_{\mathrm{c}} = s - p, \qquad R_{\mathrm{c}} \overset{\mathrm{def}}{=} |\mathbf{R}_{\mathrm{c}}| = \sqrt{\rho^2 + s_{\mathrm{c}}^2}, \tag{S61}$$

where $s_{\mathrm{c}}$ is the shifted longitudinal distance, while the definition of $\boldsymbol{\rho}$ in eq (S9) stays valid (invariant to any such shift).

The image electron propagates with the reflected speed through the reflected electron origin, but the same crossing point:

$$\tilde{\mathbf{v}} \overset{\mathrm{def}}{=} \left(\bar{\mathbf{I}} - 2\bar{\mathbf{I}}_z\right) \cdot \mathbf{v}, \qquad \tilde{\mathbf{r}}_0 \overset{\mathrm{def}}{=} \left(\bar{\mathbf{I}} - 2\bar{\mathbf{I}}_z\right) \cdot \mathbf{r}_0, \tag{S62}$$

where here and further a tilde denotes the reflected quantities (related to the image trajectory). The coordinates with respect to this trajectory are:

$$\tilde{s} \overset{\mathrm{def}}{=} \hat{\tilde{\mathbf{v}}} \cdot (\mathbf{r} - \tilde{\mathbf{r}}_0) = s(\tilde{\mathbf{r}}), \qquad \tilde{s}_{\mathrm{c}} \overset{\mathrm{def}}{=} \tilde{s} - p, \qquad \tilde{\boldsymbol{\rho}} \overset{\mathrm{def}}{=} \left(\bar{\mathbf{I}} - \hat{\tilde{\mathbf{v}}} \otimes \hat{\tilde{\mathbf{v}}}\right) \cdot \mathbf{R}_{\mathrm{c}}, \qquad \tilde{\rho} \overset{\mathrm{def}}{=} |\tilde{\boldsymbol{\rho}}| = \rho(\tilde{\mathbf{r}}), \tag{S63}$$

where alternative expressions are based on keeping the trajectory intact and reflecting the probe point instead, $\tilde{\mathbf{r}} \overset{\mathrm{def}}{=} \left(\bar{\mathbf{I}} - 2\bar{\mathbf{I}}_z\right) \cdot \mathbf{r}$.

We will also need the following for hyperbolic substitution inside integrals:

$$u(\rho, s) \overset{\mathrm{def}}{=} \operatorname{arsinh}\left(\frac{s_{\mathrm{c}}}{\rho}\right), \tag{S64}$$

where the arguments of $u$ are further omitted. This function satisfies the following properties:

$$\frac{\partial u}{\partial s} = \frac{1}{R_{\mathrm{c}}}, \qquad \frac{\partial u}{\partial \rho} = -\frac{s_{\mathrm{c}}}{\rho R_{\mathrm{c}}}, \qquad e^{-k_{\mathrm{t}}\rho \cosh(w-u)} = e^{ikR_{\mathrm{c}} - \mathrm{i}\xi s_{\mathrm{c}}}. \tag{S65}$$

where we used eq (S14). Note that $s_{\mathrm{c}}$ is a natural variable to calculate $u$ but derivatives with respect to $s$ and $s_{\mathrm{c}}$ are completely equivalent.

Using the above definitions, we aim for the transmission contribution analogous to eqs (S49)–(S51), but tracking the finite integration limit:

$$\begin{aligned} \int_{z'\sigma_z>0} \mathrm{d}^3\mathbf{r}' \frac{e^{\mathrm{i}k|\mathbf{r}-\mathbf{r}'|}}{|\mathbf{r}-\mathbf{r}'|} \delta^{(2)}(\boldsymbol{\rho}') e^{\mathrm{i}\xi s'} &= I_0^+(\rho, s) \overset{\mathrm{def}}{=} \int_p^\infty \mathrm{d}s' \frac{e^{\mathrm{i}k\sqrt{\rho^2+(s-s')^2}} e^{\mathrm{i}\xi s'}}{\sqrt{\rho^2+(s-s')^2}} \\ &= e^{\mathrm{i}\xi s} \int_{-\infty}^u \mathrm{d}t\; e^{-k_{\mathrm{t}}\rho \cosh(t-w)} = e^{\mathrm{i}\xi s} K_0(k_{\mathrm{t}}\rho, w-u), \end{aligned} \tag{S66}$$

where the condition in the 3D integral corresponds to $z < 0$ for $\sigma_z < 0$ (as is natural for transmission), but we write it in a more general form, corresponding to $+\infty$ limit in the line integral (the electron moves *into* the corresponding half-space), justifying the choice of superscript for $I_0^+$.

A complementary integral $I_0^-$ is defined with integration over $s'$ from $-\infty$ to 0 (and over $t$ from $u$ to $\infty$), corresponding to electron moving out of the half-space:

$$\int_{z'\sigma_z<0} \mathrm{d}^3\mathbf{r}' \frac{e^{\mathrm{i}k|\mathbf{r}-\mathbf{r}'|}}{|\mathbf{r}-\mathbf{r}'|} \delta^{(2)}(\boldsymbol{\rho}') e^{\mathrm{i}\xi s'} = I_0^-(\rho, s) = e^{\mathrm{i}\xi s} K_0(k_{\mathrm{t}}\rho, u-w), \tag{S67}$$

which also follows from:

$$I_0^+(\rho, s) + I_0^-(\rho, s) = I_0(\rho, s), \tag{S68}$$

based on eq (S52).

Integral over lower half-space for any $\mathbf{v}$ can, thus, be generally written as $I_0^{-\sigma_z}(\rho, s)$ with an abuse of notation equating $\pm$ and $\pm 1$ in the superscript, justifying further use of $I^\pm$ as building blocks for all contributions to both incident and auxiliary fields. Note also, that the used notation ensures that the integrals themselves do not explicitly depend on $\sigma_z$, while their further usage does have this dependence. First, let us derive all relevant properties of these integrals, using the generalization

$$I_\nu^\pm(\rho, s) \stackrel{\text{def}}{=} e^{\mathrm{i}\xi s} K_\nu\big(k_\mathrm{t}\rho, \pm(w - u)\big). \tag{S69}$$

Note also that apart from parameters $k$ and $\xi$, the integrals implicitly depend on $p$, which is important in discussion of any limits, where $p$ varies.

The derivatives are obtained using eqs (S18), (S65):

$$\begin{gathered}
\frac{\partial I_0^\pm(\rho, s)}{\partial u} = \pm e^{\mathrm{i}kR_\mathrm{c} + i\xi p} \Longrightarrow \\
\frac{\partial I_0^\pm(\rho, s)}{\partial s} = \mathrm{i}\xi I_0^\pm(\rho, s) \pm \frac{e^{\mathrm{i}kR_\mathrm{c} + i\xi p}}{R_\mathrm{c}}, \qquad \frac{\partial I_0^\pm(\rho, s)}{\partial \rho} = -k_\mathrm{t} I_1^\pm(\rho, s) \mp \frac{s_\mathrm{c} e^{\mathrm{i}kR_\mathrm{c} + i\xi p}}{\rho R_\mathrm{c}}.
\end{gathered} \tag{S70}$$

This, together with eq (S54), implies:

$$\begin{aligned}
\left(\bar{\mathbf{I}} + \frac{\nabla \otimes \nabla}{k^2}\right) \cdot \hat{\mathbf{v}} I_0^\pm(\rho, s) = &-\frac{\mathrm{i}}{\beta_1^2 \gamma_1} \left(I_1^\pm(\rho, s)\hat{\boldsymbol{\rho}} - \frac{\mathrm{i}}{\gamma_1} I_0^\pm(\rho, s)\hat{\mathbf{v}}\right) \\
&\pm \frac{e^{\mathrm{i}kR_\mathrm{c} + i\xi p}}{k^2 R_\mathrm{c}} \left[(\mathrm{i}kR_\mathrm{c} - 1)\frac{\mathbf{R}_\mathrm{c}}{R_\mathrm{c}^2} + \mathrm{i}\xi \left(\hat{\mathbf{v}} - \frac{s_\mathrm{c}}{\rho}\hat{\boldsymbol{\rho}}\right)\right].
\end{aligned} \tag{S71}$$

Let us consider behavior of integrals $I_\nu^\pm(\rho, s)$ in the limit $\rho/s \to 0$ (and bounded $\rho$). The asymptotic regime depends on $\sigma_u \stackrel{\text{def}}{=} \operatorname{sgn} u = \operatorname{sgn} s_\mathrm{c}$, which specific values are discussed below. For any sign, the considered limit implies $s_\mathrm{c} \to \sigma_u R_\mathrm{c}$, $u \to \sigma_u \infty$, and

$$\frac{k_\mathrm{t}\rho e^{\sigma_u(u - w)}}{2} \xrightarrow[\rho/s \to 0]{} \mathrm{i}R_\mathrm{c}(\sigma_u \xi - k), \tag{S72}$$

where we used eq (S65). Then condition $\operatorname{Re} \eta \to \infty$ for the second argument of $K_\nu$ is satisfied for functions $I_\nu^{-\sigma_u}(\rho, s)$, thus, eqs (S35) and (S40) lead to

$$I_0^{-\sigma_u}(\rho, s) \xrightarrow[\rho/s \to 0]{} e^{\mathrm{i}\xi s} E_1[\mathrm{i}R_\mathrm{c}(\sigma_u \xi - k)], \qquad I_1^{-\sigma_u}(\rho, s) \xrightarrow[\rho/s \to 0]{} \frac{e^{\mathrm{i}kR_\mathrm{c} + \mathrm{i}\xi p}}{k_\mathrm{t}\rho}. \tag{S73}$$

The limit of $I_0^{-\sigma_u}(\rho, s)$ is finite, apart for logarithmic singularity for $\sigma_u = 1$ and $\beta_1 = 1$, when the Cherenkov cone collapses into a single ray hitting the probe point. The same conclusion can also be obtained by taking the limit directly in eq (S66): if $s < s'$ in the whole integration domain, the oscillatory factor vanishes and the integral diverges at infinity. Still, the case of $\beta_1 = 1$ requires special consideration due to eq (S16) and $k_\mathrm{t} \to 0$.

We further consider two specific cases. First, combining the above limit with fixed $s$ leads to $\rho \to 0$, then $\mathbf{r}$ lies on electron trajectory above the crossing point and $\sigma_u = \sigma_z$ (since $p = \mathrm{const}$). Thus, eq (S73) describes the contributions of lower half-spaces for any $\mathbf{v}$. The second case is fixed $\rho$ and $R_\mathrm{c} \to \infty$ together with $v_z \to 0$, corresponding to grazing or parallel electron trajectories. Assuming that $\mathbf{r}_0$ is fixed in the vicinity of $\mathbf{r}$, we have $|s| \ll |s_\mathrm{c}|$ and, hence, $\sigma_u = -\operatorname{sgn} p = \sigma_z \operatorname{sgn} z_0$. Now lower half-space contributions are described by eq (S73) only for $z_0 > 0$. Moreover, $I_0^{-\sigma_u}(\rho, s)$ vanishes in this limit (see below).

Another interesting limit is $R_\mathrm{c} \to \infty$ for fixed $\mathbf{v}$ ($v_z \neq 0$), corresponding to the interface moving down or (to keep $z = 0$ for the interface) both $\mathbf{r}$ and $\mathbf{r}_0$ moving simultaneously away from the interface. In this case $\mathbf{r} - \mathbf{r}_0$ is fixed, while $|\mathbf{r} - \tilde{\mathbf{r}}_0| \to \infty$. On the one hand, for the main trajectory $s_\mathrm{c} \to \sigma_z \infty$ and $\rho$ is fixed; thus, eq (S73) applies as is. On the other hand, for the reflected trajectory, $s_\mathrm{c}$ may be finite (if incidence angle is close to 45°), but then $\rho \to \infty$. In any case, $R_\mathrm{c} = \rho \cosh u \leq \rho e^{|u|}$ implying that eq (S34) is directly applicable, leading to

$$R_\mathrm{c} \to \infty: \; I_0^{-\sigma_u}(\rho, s) \sim \mathrm{i}\frac{e^{\mathrm{i}kR_\mathrm{c} + \mathrm{i}\xi p}}{kR_\mathrm{c} - \xi s_\mathrm{c}}, \qquad I_1^{-\sigma_u}(\rho, s) \sim \frac{e^{\mathrm{i}kR_\mathrm{c} + \mathrm{i}\xi p}}{k_\mathrm{t}\rho}, \tag{S74}$$

which expectedly conforms to eq (S73). Note, however, that $\sigma_u$ for the reflected trajectory is $+1$ or $-1$ for incidence angle less or greater than 45°, respectively (assuming original $v_z < 0$). Complementary contributions (with different signs of superscripts) can be deduced from eq (S68).

Finally, the typical experimental conditions of EELS for nanoparticles lead to relatively small phase shifts, which corresponds to the quasi-static limit $k \to 0$. More specifically, this means that $kR_{\mathrm{c}}$, $\xi s_{\mathrm{c}}$, $k_{\mathrm{t}}\rho \ll 1$ and they are all of the same order, thus we avoid the cases of $\beta_1 \ll 1$ or $\gamma_1 \gg 1$. Fortunately, both $u$ and $w$ are independent of $k$, thus we can combine eq (S23) with series of $K_\nu(\zeta)$ to obtain all non-vanishing orders:

$$I_0^{\pm}(\rho, s) \underset{k \to 0}{\longrightarrow} \pm (u - w) - \gamma_{\mathrm{E}} - \ln\frac{k_{\mathrm{t}}\rho}{2}, \qquad I_1^{\pm}(\rho, s) \underset{k \to 0}{\longrightarrow} \frac{1}{k_{\mathrm{t}}\rho} + \mathrm{i}\gamma_1 \frac{s \pm (R_{\mathrm{c}} - \beta_1 s_{\mathrm{c}})}{\rho}, \tag{S75}$$

where $\gamma_{\mathrm{E}}$ is Euler’s constant and $\sinh(u - w)$ is transformed similar to eq (S65).

### S5.2 Main expressions for the fields

Not limiting ourselves to a specific sign of $v_z$, the transmission contribution is obtained analogous to eq (S53) with $I_0^{-\sigma_z}$ instead of $I_0$:

$$\mathbf{E}_{\mathrm{tr}}(\mathbf{r}) = -\frac{\mathrm{i}q\omega\mu_0}{4\pi} \left( \bar{\mathbf{I}} + \frac{\nabla \otimes \nabla}{k^2} \right) \hat{\mathbf{v}} I_0^{-\sigma_z}(\rho, s). \tag{S76}$$

The reflected (image) contribution is based on the integral $I_0^{\sigma_z}(\tilde{\rho}, \tilde{s})$, for which all the above properties remain valid when all variables are replaced by the ones with tilde, including $\tilde{u} \overset{\text{def}}{=} u(\tilde{\rho}, \tilde{s})$. The result is thus:

$$\mathbf{E}_{\mathrm{ref}}(\mathbf{r}) = -\frac{\mathrm{i}q\omega\mu_0}{4\pi} \left( \bar{\mathbf{I}} + \frac{\nabla \otimes \nabla}{k^2} \right) \hat{\tilde{\mathbf{v}}} I_0^{\sigma_z}(\tilde{\rho}, \tilde{s}). \tag{S77}$$

The sum of these two contributions can be represented as

$$\mathbf{E}_{\mathrm{tr}}(\mathbf{r}) + \mathbf{E}_{\mathrm{ref}}(\mathbf{r}) = -\frac{q\omega\mu_0}{4\pi\beta_1^2\gamma_1} [\mathbf{F}(\mathbf{r}, \mathbf{r}_0, \mathbf{v}) + \mathbf{F}(\mathbf{r}, \tilde{\mathbf{r}}_0, \tilde{\mathbf{v}})], \tag{S78}$$

where we cancelled the terms proportional to $\mathbf{R}_{\mathrm{c}}$ in eq (S71), and introduced the following function:

$$\mathbf{F}(\mathbf{r}, \mathbf{r}_0, \mathbf{v}) \overset{\text{def}}{=} I_1^{-\sigma_z}(\rho, s)\hat{\boldsymbol{\rho}} - \frac{\mathrm{i}}{\gamma_1} I_0^{-\sigma_z}(\rho, s)\hat{\mathbf{v}} + \sigma_z \frac{e^{\mathrm{i}kR_{\mathrm{c}} + \mathrm{i}\xi p}}{k_{\mathrm{t}}R_{\mathrm{c}}} \left( \hat{\mathbf{v}} - \frac{s_{\mathrm{c}}}{\rho}\hat{\boldsymbol{\rho}} \right). \tag{S79}$$

The physical meaning of this expression is, up to a constant and cancelled term, the field produced at $\mathbf{r}$ by an electron flying with speed $\mathbf{v}$ through $\mathbf{r}_0$ in a homogeneous medium, but only from the part of the trajectory with $z < 0$. In contrast to eq (S55), $\mathbf{F}$ depends on both $\mathbf{r}$ and $\mathbf{r}_0$ independently, since $\rho$ and $s$ are determined by $\mathbf{r} - \mathbf{r}_0$, while $p$ (implicitly used for $s_{\mathrm{c}}$, including inside $I_\nu^{\pm}$) depends only on $\mathbf{r}_0$. The value of $p$ is the same for transmitted and reflected trajectories and allows for simple translation along the trajectory (for any $t$):

$$\mathbf{F}(\mathbf{r}, \mathbf{r}_0, \mathbf{v}) = e^{i\xi t}\mathbf{F}(\mathbf{r}, \mathbf{r}_0 + \hat{\mathbf{v}}t, \mathbf{v}). \tag{S80}$$

The last term in eq (S79) compensates singularity $I_1^{-\sigma_z}(\rho, s)$ when $\rho \to 0$. The latter follows from eq (S73) and $s_{\mathrm{c}} \to \sigma_{\mathrm{z}}R_{\mathrm{c}}$, proving that $\mathbf{F}(\mathbf{r}, \mathbf{r}_0, \mathbf{v})$ is regular for any $\mathbf{r}$ in the upper half-space and any $\mathbf{r}_0$, $\mathbf{v}$. That is expected due to sources being present only below the interface. Moreover, the field is continuous around $v_z = 0$ since:

$$\mathbf{F}(\mathbf{r}, \mathbf{r}_0, \mathbf{v}) \underset{v_z \to 0}{\longrightarrow} \begin{cases} 0, & z_0 > 0, \\ \mathbf{F}_0(\mathbf{r} - \mathbf{r}_0, \mathbf{v}), & \mathrm{z}_0 < 0. \end{cases} \tag{S81}$$

where the first case follows directly from eqs (S73), after which the remaining value of $I_1^{-\sigma_z}(\rho, s)$ cancels the last term in (S79) as for $\rho \to 0$ singularity above. For the second case we first replace the integrals by complementary ones through eq (S68). Then the complete integrals are collected into the full-line contribution $\mathbf{F}_0(\mathbf{r} - \mathbf{r}_0, \mathbf{v})$ while remaining incomplete ones cancel with the last term in (S79), where now $\sigma_z s_{\mathrm{c}} = -R_{\mathrm{c}}$. Note also that eq (S78) as a whole is invariant to the reflection ($\mathbf{v} \leftrightarrow$ $\tilde{\mathbf{v}}$**)**, as it should be since these two cases have exactly the same two trajectories (albeit interchanged) in the lower half-space (see Figure S1).

Finally, the complete incident field for any $\mathbf{v}$ can be obtained from eqs (S53), (S58), (S78).

$$\mathbf{E}_{\mathrm{inc}}(\mathbf{r}) = -\frac{q\omega\mu_0}{4\pi\beta_1^2\gamma_1}\{\mathbf{F}_0(\mathbf{r}-\mathbf{r}_0,\mathbf{v}) + r_{\mathrm{st}}[\mathbf{F}(\mathbf{r},\mathbf{r}_0,\mathbf{v}) + \mathbf{F}(\mathbf{r},\tilde{\mathbf{r}}_0,\tilde{\mathbf{v}})]\}, \tag{S82}$$

Similar to that for eq (S56), the auxiliary field can be obtained by inverting both $q$ and $\mathbf{v}$ in all equations, resulting in:

$$\mathbf{E}_{\mathrm{a,tr}}(\mathbf{r}) + \mathbf{E}_{\mathrm{a,ref}}(\mathbf{r}) = \frac{q\omega\mu_0}{4\pi\beta_1^2\gamma_1}[\mathbf{F}(\mathbf{r},\mathbf{r}_0,-\mathbf{v}) + \mathbf{F}(\mathbf{r},\tilde{\mathbf{r}}_0,-\tilde{\mathbf{v}})]. \tag{S83}$$

The complete auxiliary field is obtained from eqs (S56), (S59), (S83):

$$\mathbf{E}_{\mathrm{a}}(\mathbf{r}) = \frac{q\omega\mu_0}{4\pi\beta_1^2\gamma_1}\{\mathbf{F}_0(\mathbf{r}-\mathbf{r}_0,-\mathbf{v}) + r_{\mathrm{st}}[\mathbf{F}(\mathbf{r},\mathbf{r}_0,-\mathbf{v}) + \mathbf{F}(\mathbf{r},\tilde{\mathbf{r}}_0,-\tilde{\mathbf{v}})]\}. \tag{S84}$$

One can shift the electron origin to $\mathbf{r}_{\mathrm{c}}$ by extracting factors $e^{\pm i\xi p}$ according to eq (S80), then four $\mathbf{F}$-functions in eqs (S82), (S84) will differ only by their last (direction) arguments. This will effectively set $p = 0$ in the definitions of $I_\nu^{\pm}(\rho, s)$. However, in contrast to eq (S56), there are generally no simple relations between $\mathbf{E}_{\mathrm{a}}(\mathbf{r})$ and $\mathbf{E}_{\mathrm{inc}}(\mathbf{r})$ since the involved second arguments of incomplete modified Bessel functions are $\sigma_z u \pm w$ and $-\sigma_z\tilde{u} \pm w$, no two of which are related to each other by inversion or conjugation. The latter limitation is relaxed when $u = \tilde{u}$ or $|u|, |\tilde{u}| \to \infty$, which corresponds to special cases discussed in the next section.

Another special case is the limit of small sizes (or $k \to 0$), for which it is straightforward to derive expressions for function $\mathbf{F}$ and final fields from eq (S75). They are cumbersome, so we only mention that

$$k \to 0:\ \mathbf{F}(\mathbf{r},\mathbf{r}_0,\mathbf{v}) = \mathcal{O}\left(\frac{1}{k_{\mathrm{t}}\rho}\right), \qquad \mathbf{E}_{\mathrm{sub}}(\mathbf{r}), \mathbf{E}_{\mathrm{a,sub}}(\mathbf{r}) = \mathcal{O}\left(\frac{1}{k_{\mathrm{t}}\min(\rho,\tilde{\rho})}\right), \tag{S85}$$

where the main singular terms originate from $I_1^{\pm}(\rho, s)$ and the last term in eq (S79). If we additionally consider both media non-absorbing and $\beta_1 < 1$, then $\mathbf{E}_{\mathrm{sub}}(\mathbf{r})$ and $\mathbf{E}_{\mathrm{a,sub}}(\mathbf{r})$ are approximately connected, since

$$\mathbf{E}_{\mathrm{a,sub}}(\mathbf{r}) + \mathbf{E}_{\mathrm{sub}}^{*}(\mathbf{r}) \xrightarrow[k\to 0]{} \frac{q\omega\mu_0}{\pi\beta_1^2\gamma_1} r_{\mathrm{st}}\mathrm{i}|\hat{v}_z|\mathbf{e}_z\left(\beta_1\gamma_1 - \frac{\mathrm{Re}\,w}{\gamma_1}\right), \tag{S86}$$

which is a constant that is negligible with respect to the magnitude of the fields themselves. This relation follows from the fact that most of the terms in $\mathbf{F}(\mathbf{r},\mathbf{r}_0,\mathbf{v})$ under these conditions are either 1) real and invariant to inversion of $\mathbf{v}$ or 2) imaginary and sign-changing under inversion of $\mathbf{v}$ – both of them cancel with corresponding terms from $-\mathbf{F}(\mathbf{r},\mathbf{r}_0,-\mathbf{v})$. The remaining terms (imaginary and invariant to inversion of $\mathbf{v}$) are contained in all three parts of eq (S79), but the ones proportional to $\hat{\boldsymbol{\rho}}$ cancel out. The final direction $\mathbf{e}_z$ results from combination of the terms proportional to $\hat{\mathbf{v}}$ with their reflected counterparts. The common phase factor $e^{-\mathrm{i}\xi p}$ is omitted in eq (S86) since it is 1 in the considered limit of $k \to 0$. The result is related to the radiation from the crossing point, as discussed in Section S6 below.

Finally, note that shifting both $\mathbf{r}$ and $\mathbf{r}_0$ away from the interface leads to expected vanishing of substrate contributions (for fixed $v_z \neq 0$):

$$\mathbf{E}_{\mathrm{sub}}(\mathbf{r}), \mathbf{E}_{\mathrm{a,sub}}(\mathbf{r}) \xrightarrow[R_{\mathrm{c}}\to\infty]{} 0, \tag{S87}$$

where vanishing of transmitted contribution, as well as that of reflected ones for small incidence angles, follows from eq (S74) similar to the first line of eq (S81) above. For larger incidence angles $\sigma_u$ changes sign, then second line of eq (S81) becomes relevant, but $\tilde{\rho}$ necessarily increases with $R_{\mathrm{c}}$ leading to decay of $\mathbf{F}_0(\mathbf{r}-\tilde{\mathbf{r}}_0,\tilde{\mathbf{v}})$.

### S5.3 Perpendicular and parallel beams

Not surprisingly, the field expressions become much simpler for special directions with respect to the interface. Perpendicular incidence corresponds to $\hat{\mathbf{v}} = -\mathbf{e}_z$ and, thus, all expressions are obtained directly from the general case, using

$$\hat{\tilde{\mathbf{v}}} = \mathbf{e}_z, \qquad s = z_0 - z, \qquad p = z_0, \qquad s_\mathrm{c} = -z = -\tilde{s}_\mathrm{c}, \qquad \tilde{s} = z_0 + z, \qquad \tilde{\boldsymbol{\rho}} = \boldsymbol{\rho}. \tag{S88}$$

Since the full-line contribution remains practically the same, we present only the substrate effect:

$$\begin{aligned}
&\mathbf{E}_\mathrm{sub}^{\perp}(\mathbf{r}) = -\frac{q\omega\mu_0}{4\pi\beta_1^2\gamma_1} r_\mathrm{st} \\
&\times \left\{ [I_1^+(\rho, z_0 - z) + I_1^-(\rho, z_0 + z)]\hat{\boldsymbol{\rho}} + \frac{\mathrm{i}}{\gamma_1} [I_0^+(\rho, z_0 - z) - I_0^-(\rho, z_0 + z)]\mathbf{e}_z \right. \\
&\qquad\qquad \left. + 2\frac{e^{\mathrm{i}kR_c + \mathrm{i}\xi z_0}}{k_\mathrm{t} R_\mathrm{c}} \left( \mathbf{e}_z - \frac{z}{\rho}\hat{\boldsymbol{\rho}} \right) \right\},
\end{aligned} \tag{S89}$$

while auxiliary field is very similar:

$$\mathbf{E}_\mathrm{a,sub}^{\perp}(\mathbf{r}) = -e^{-2\mathrm{i}\xi z_0} \mathbf{E}_\mathrm{sub}^{\perp}(\mathbf{r}), \tag{S90}$$

where the phase factor comes from:

$$\mathbf{F}(\mathbf{r}, \mathbf{r}_0, \pm\mathbf{e}_z) = e^{\mp 2\mathrm{i}\xi z_0} \mathbf{F}(\mathbf{r}, \tilde{\mathbf{r}}_0, \pm\mathbf{e}_z), \tag{S91}$$

based on eq (S80).

Field expressions, eqs (S89) and (S90), agree with those derived in [S9], where $e^{\mathrm{i}\xi z_0} K_\nu^{\pm}$ denoted the same integrals as $I_\nu^{\pm}(\rho, z_0 \mp z)$ here. This agreement is up to an overall sign difference ($q$ is defined to be negative there), which is due to sign error in eq (32) of [S9], but it does not affect any measurable results.

Now let the beam become parallel to the interface. Again, the full-line contribution remains the same, while the result for surface contribution follows directly from (S81):

$$\mathbf{E}_\mathrm{sub}^{\parallel}(\mathbf{r}) = -\frac{q\omega\mu_0}{4\pi\beta_1^2\gamma_1} r_\mathrm{st} \mathbf{F}_0(\mathbf{r} - \tilde{\mathbf{r}}_0, \mathbf{v}). \tag{S92}$$

The result for auxiliary fields is completely analogous:

$$\mathbf{E}_\mathrm{a,sub}^{\parallel}(\mathbf{r}) = \frac{q\omega\mu_0}{4\pi\beta_1^2\gamma_1} r_\mathrm{st} \mathbf{F}_0(\mathbf{r} - \tilde{\mathbf{r}}_0, -\mathbf{v}) = e^{-2\mathrm{i}\xi s} \left( 2\hat{\mathbf{v}} \otimes \hat{\mathbf{v}} - \bar{\mathbf{I}} \right) \mathbf{E}_\mathrm{sub}^{\parallel}(\mathbf{r}), \tag{S93}$$

which shows that relation between standard and auxiliary fields, given by eq (S56), works both for substrate contribution and the total fields. This is fully expected, since the transition contribution disappears and the reflection one corresponds to the full-line integral over the shifted trajectory (through $\tilde{\mathbf{r}}_0$). Moreover, the parallel case justifies a separate numerical branch in the implementation since it avoids computation of the incomplete modified Bessel functions.

## S6. Accuracy of the image approximation and the role of transition radiation

The incident and auxiliary fields of Section S5 are derived in the image approximation – only the image terms S43 and S47 of the interface tensors are retained, which yields closed-form expressions. The justification is threefold.

First, a scaling argument. The image parts of the reflection and transmission tensors are of order $R^{-3}$ (with $R$ the relevant source–observation distance), while the corrections associated with the Sommerfeld integrals are only of order $R^{-1}$. This scaling follows from the explicit expressions of Section S3: for small $kR$, the image term (S43) inherits the electrostatic near-zone singularity of the free-space tensor (S41), whose leading terms scale as $R^{-3}$, whereas the dynamic (Sommerfeld) corrections completing the exact tensors are outgoing solutions of the wave equation and therefore decay as radiating fields, of order $R^{-1}$, at large distances. The norms of the interface tensors are largest for $\mathbf{r}$ and $\mathbf{r}'$ close to the interface and to each other – and it is precisely for such configurations that the image method is exact. In other words, the approximation is best exactly where the field matters most: near the beam and near the interface, where supported nanoparticles reside.

Second, a structural consideration. The volume integral equation is solved with the complete Green’s tensors (including the Sommerfeld integrals), so the resonance positions, determined by the self-consistent particle response, are not affected by the approximation; the Sommerfeld corrections omitted from the incident field are smooth, long-range contributions and are therefore expected to alter the absolute amplitude of the plasmon peaks rather than their position in the spectrum.

Third, an energy-budget consideration. In a nonabsorbing homogeneous medium with $\beta_1 < 1$ it is known that $\mathbf{E}_{\mathrm{a}}(\mathbf{r}) = -\mathbf{E}_{\mathrm{inc}}^{*}(\mathbf{r})$, see eq (S57), which implies $W_{\mathrm{enh}} = W_{\mathrm{ext}}$ [S10,S11]. In the present geometry, this equality holds for the bulk parts of the fields, while for the contributions from non-absorbing substrate – only approximately so and at small distances. The non-conservative part is described by eq (S86) and is related to the transition radiation [S12] from the crossing point – the part of the field that does not decay exponentially at larger distances. For real $\beta_1 < 1$ (when $\operatorname{Re} w = \operatorname{artanh} \beta_1$), the multiplier in eq (S86) can be written as $\beta_1\gamma_1 - \frac{\operatorname{artanh} \beta_1}{\gamma_1} = \frac{\beta_1^3\gamma_1}{2} \int_{-1}^{1} \mathrm{d}\,x \, \frac{1-x^2}{1-\beta_1^2 x^2}$, i.e., as the angular overlap ($x = \cos\theta$) of the transition-radiation amplitude of a charge crossing a perfectly reflecting interface, $\propto \beta_1 \sin\theta/(1 - \beta_1^2 \cos^2\theta)$ [S13], with the far-field pattern of a vertical dipole, $\propto \sin\theta$, which represents a small particle at the interface. For $\beta_1 \ll 1$ it reduces to $2\beta_1^3/3$. While our hybrid approach (image method + full-wave Green’s tensor) does reproduce the small-distance limit of this radiation, it is not expected to be accurate at larger ones. Quantitatively, the image approximation of the incident field is accurate when $k_{\mathrm{t}}\rho \ll 1$, $\omega z/v \ll 1$, and $kR_{\mathrm{c}} \ll 1$, i.e., close to the beam axis, to the interface, and to the beam entry point, respectively. Still, even when the image method is inaccurate for the remote parts of a large nanoparticle, it still describes the incident field well where the field is at its maximum; therefore $W_{\mathrm{enh}} \approx W_{\mathrm{ext}}$ for many practical configurations with a nonabsorbing upper medium. Consistently with this analysis, the comparisons in the main text focus on resonance energies and normalized maps.

## S7. Software implementation

Calculation of the Sommerfeld integrals [eq (S44)] in ADDA is based on the NEC2 package.[S14] It is a well-tested code used in many electromagnetic simulation codes, but limited to real $m_1 > 0$ (the same limitation applies to the surface mode of ADDA). NEC2 has sophisticated logic to choose the optimal integration path in the complex plane depending on $\rho$, $Z$, and $m_2$, to avoid the poles and branch cuts, however, it seems that this logic was designed for $\operatorname{Re} m_2 > 1$ and $\operatorname{Re} \varepsilon_2 > 0$. We have found the cases of metallic substrate (like gold in Section 2.6) where the integration contour is placed on the wrong side of the poles, leading to erroneous results. The errors in simulated EELS probabilities can then be more than 10%. We have fixed this and a few other issues (which are not relevant for the presented simulations) and tested the improved Sommerfeld integration to work accurately for any $m_2$ in the first quadrant of the complex plane, any $Z$, and a wide range of $\rho$: $10^{-4} \leq k\rho \leq 10^3$. The details of this fix and tests are described at https://github.com/adda-team/adda/issues/326 .

The tilted, perpendicular, and parallel electron-field expressions of Section S5 are implemented in the open-source code ADDA together with the EELS/CL probabilities of the main text (eqs 3 and 4). The incomplete modified Bessel functions $K_\nu(\zeta, \eta)$ are evaluated, after reduction to $\operatorname{Re} \eta \geq 0$ by eq (S18), with the series of eq (S22) for $|\zeta e^{\eta}| \leq 2$, the series of eq (S33) for $|\zeta e^{-\eta}| \leq 40$, and the large-argument expansion of eq (S25) otherwise. This keeps the evaluation robust for all beam directions, including grazing incidence, where the series of eq (S22) alone overflows. The implementation was validated against direct numerical integration: the relative error is below $10^{-9}$, except in the large-argument range, where it is below $10^{-3}$. The Sommerfeld integrals of the reflection tensor are evaluated by ADDA’s surface mode [S7]. Iterative solver settings follow the optimized parameter set of ref S1 (QMR2 solver, IGT-SO polarizability and interaction prescriptions, relaxed residual threshold $10^{-2}$), which accelerates typical metallic-nanoparticle runs by up to an order of magnitude at ~1% iterative error.

One ADDA run corresponds to one loss energy and one trajectory. The Python library ADDAwrapper automates spectra (energy scans), spectrum lines (beam-position scans), and plasmon maps (two-dimensional scans), including multi-core parallelization, collection of results, Richardson extrapolation to zero voxel size, and figure generation.

*Beam placement and singularity handling.* The incident field diverges on the beam line, so trajectories must avoid voxel centers. For perpendicular scans, the scan grid is shifted so that the beam strikes exactly in the middle between these centers, following the convention verified in ref S1. For tilted scans, no trajectory is simultaneously interstitial with respect to all voxel layers; the trajectory is then placed as close as possible to the interstitial positions. In both cases, the distance $b$ between each voxel center and the electron line is thresholded from below as $b \rightarrow \max(b, d/2)$, where $d$ is the voxel size. This regularization suppresses the divergence of the incident field for grazing and penetrating trajectories and yields smooth plasmon maps, at the price of the maps being only qualitatively correct where the beam intersects the particle [S1].

## S8. Cathodoluminescence of the model nanodisk

The EELS convergence study of Figure 2 also yields the cathodoluminescence probability: for every geometry, discretization, and beam position, EELS and CL follow from the same DDA solution, the CL probability being the scattered power integrated over the upper hemisphere (eq 4 of the main text). The resulting spectra are shown in Figure S2. In contrast to EELS, the emission is strongly suppressed near the substrate and recovers only on the scale of the emission wavelength. Moreover, even at a separation of $50h$ the collected CL exceeds the vacuum value (by 27% at the vacuum resonance of 2.74 eV). Part of the emission directed toward the substrate is reflected into the upper hemisphere and reaches the detector, where it interferes with the direct emission. With increasing separation, the collected intensity therefore does not converge to the vacuum value but oscillates, with a period of about half the emission wavelength and a slowly decaying amplitude, around a mean value that exceeds the vacuum one by the average reflectance of the interface.

This interpretation is confirmed quantitatively by the classical model of an in-plane point dipole above a planar interface [S15]: its emission into the upper hemisphere, normalized to that in vacuum, is 0.53, 1.14, and 1.23 for the separations $4h$, $10h$, and $50h$ (dipole at the disk center, i.e., at the separation plus $h/2$ above the interface; emission energy 2.74 eV; substrate refractive index 2), in agreement with the corresponding DDA ratios of the CL peaks, 0.51, 1.16, and 1.27. For large separations, the model mean value is 1.31.

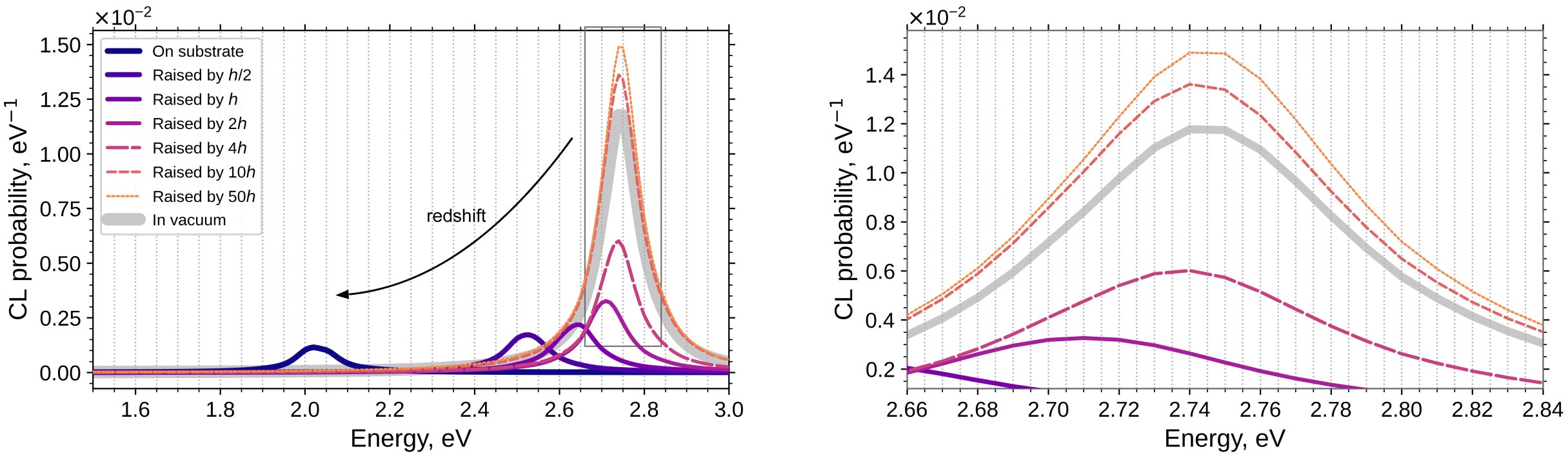

**Figure S2.** Cathodoluminescence of the model Ag nanodisk of Figure 2. CL spectra for a 100 keV electron passing at the rim of the disk (diameter 50 nm, thickness $h = 10$ nm): on the substrate (dark blue), at separations from $h/2$ to $50h$

(purple to orange), and in vacuum (thick grey line); the right panel magnifies the vacuum-resonance region. The dominant CL peak redshifts from 2.74 eV in vacuum to 2.02 eV on the substrate, mirroring the EELS behavior of Figure 2.

## S9. Simulation geometry and resonance energies of the Ag nanotriangle

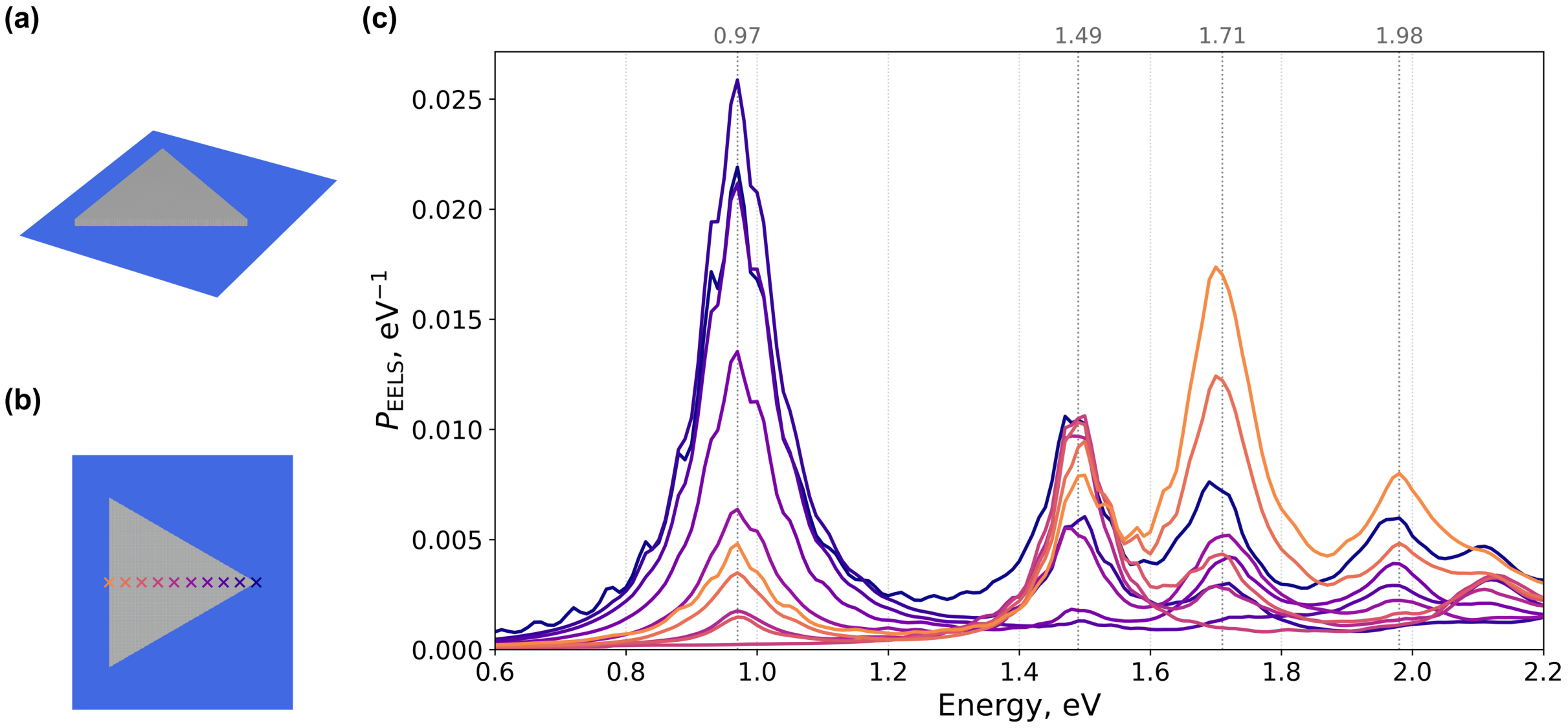

**Figure S3.** Simulation geometry of the Ag nanotriangle and determination of the simulated resonance energies. (a) Model geometry: the discretized triangular prism (side length 220 nm, thickness 10 nm, gray) on the substrate (blue), which is accounted for analytically through the semi-infinite formulation. (b) Top view of the model with the beam positions of the spectrum-line scan marked by crosses: 10 points along the symmetry axis of the triangle, from a corner, through the center, to the middle of the opposite edge; the color of each cross matches the corresponding spectrum in (c). (c) EELS spectra at the 10 beam positions (0.01 eV energy steps). The peaks define the simulated resonance energies of 0.97, 1.49, 1.71, and 1.98 eV (dotted lines), at which the plasmon maps of Figure 3 are evaluated.

## S10. Additional Au nanotetrahedron data

Comparison of EELS spectra of AuTd on substrate and in vacuum is given in Figure S4. In vacuum (dashed lines) the bottom-corner and top-corner spectra have the main peak at the same position of 2.32 eV, as required by the symmetry of the isolated tetrahedron, while different amplitudes are due to different orientations of corresponding corners with respect to the electron beam. On the substrate (solid lines) the corner modes split: the bottom corner responds at 1.94 eV and the top corner at 2.27 eV – the energies at which the plasmon maps of Figure 4 are evaluated. The weaker features at 2.4–2.5 eV arise from higher-order (edge- and face-localized) modes of the tetrahedron, which are not analyzed here.

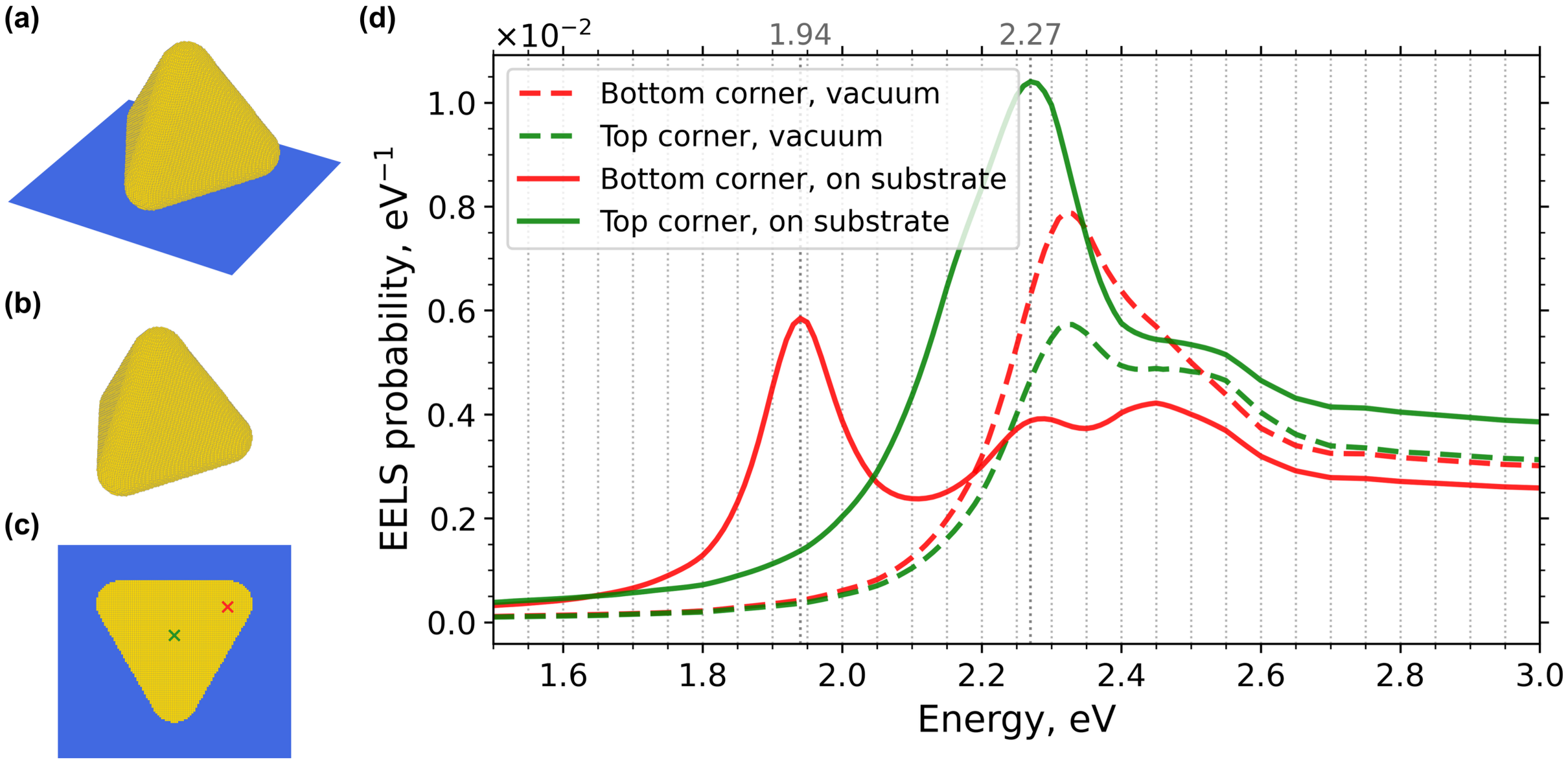

**Figure S4.** Substrate-induced splitting of the Au nanotetrahedron corner modes. (a) Simulation model: the discretized rounded tetrahedron (41 nm width, 36 nm height) (gold) on the substrate (blue), which is accounted for analytically through the semi-infinite formulation. (b) The same model in vacuum. (c) Top view with the beam positions of the single-corner EELS spectra marked by crosses: next to a bottom corner and at the projection of the top corner; the color of each cross matches the corresponding spectra in (d). (d) EELS spectra at these positions.

## S11. Au-on-Au CL simulation details

The CL simulations of the Au ridge nanoantenna (Figure 5) treat the metal-on-metal geometry with the same machinery as the dielectric supports: the rounded half-rod (800 nm long and 120 nm wide at half height, 130 nm high; its half-elliptical cross-section widens to 138 nm at the base) is discretized into 404,289 voxels of 3 nm size, and the single-crystal Au substrate enters analytically through the semi-infinite formulation, with the particle and the substrate described by the same dispersive optical constants of McPeak et al. (ref 40 of the main text). The CL probability is obtained from the scattered field integrated over the upper hemisphere, matching the parabolic-mirror collection of the experiment; the transition-radiation background is not included (see main text). To select the wavelengths of the simulated emission maps, CL spectra were computed in 1 nm steps at three beam positions along the antenna axis, in the aloof geometry with the beam just outside the antenna edge (Figure S5a). The spectra reproduce the emission maxima of the experimental wavelength–position scan near 600 and 700 nm (Figure S5b,c), and the emission maps of Figure 5 are evaluated at these two wavelengths. The simulated spectra additionally show a feature near 540 nm (≈2.30 eV) at all three beam positions; its weak dependence on the position along the antenna identifies it as the transverse mode of the ridge cross-section, rather than one of the longitudinal Fabry–Pérot modes studied here. It is not resolved in the experimental scan, whose beam positions lie on the antenna axis and therefore, by symmetry, couple only weakly to this mode; at these photon energies the mode is additionally damped by the interband transitions of Au.

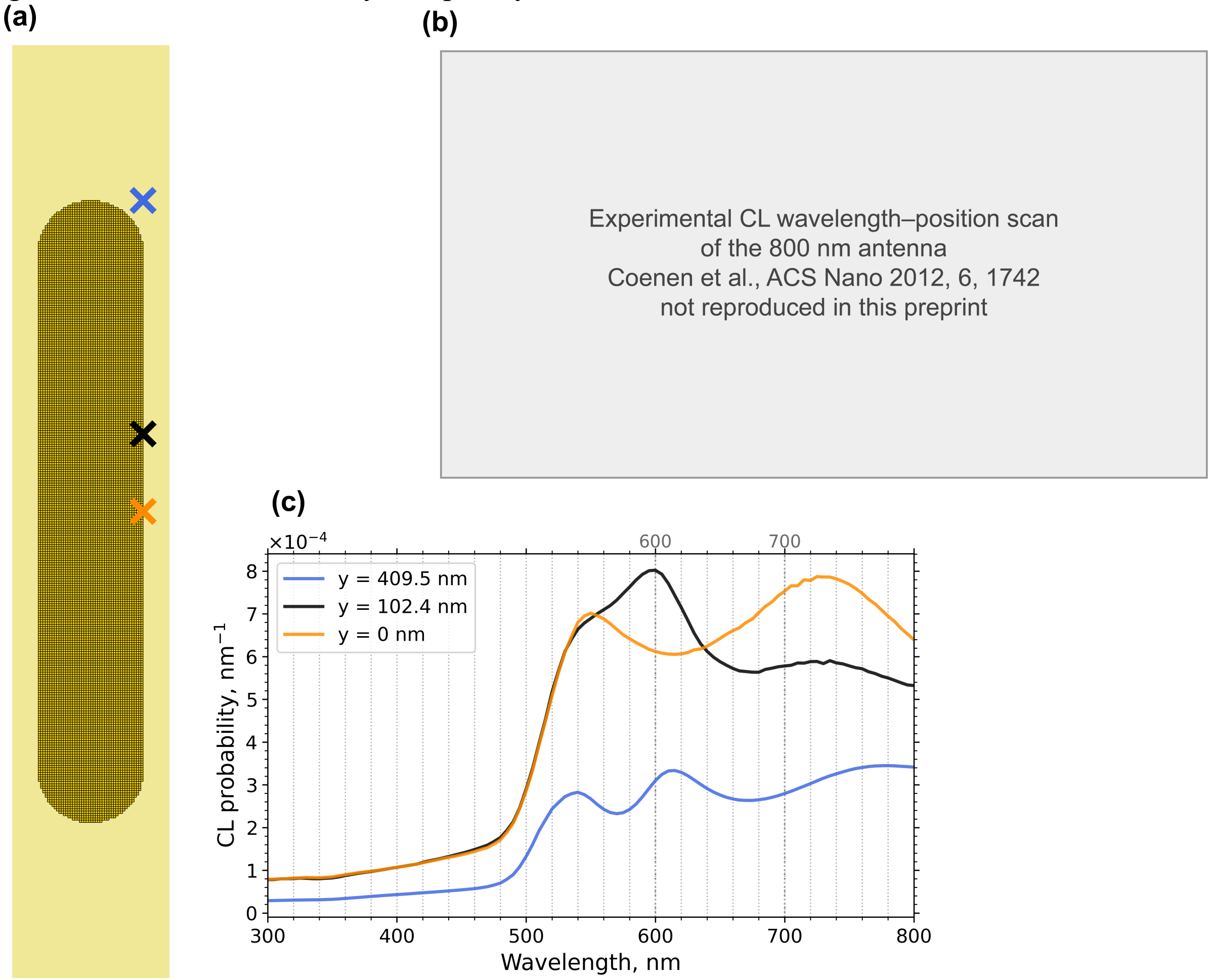

**Figure S5.** Selection of the CL wavelengths for the Au ridge nanoantenna. (a) Top view of the simulation model: the discretized rounded half-rod (gold) on the Au substrate (khaki), which is accounted for analytically through the semi-infinite formulation. Crosses mark the electron-beam positions of the simulated CL spectra: the beam passes 69 nm from the antenna axis, just outside the antenna edge, at distances of 0 (orange), 102.4 nm (black), and 409.5 nm (blue) from the antenna center along its axis. (b) Experimental CL wavelength–position scan of the 800 nm antenna, published as Figure 2c of Coenen et al. (ACS Nano 2012, 6, 1742–1750); shown as a placeholder in this preprint because permission to reproduce it is pending. (c) Simulated CL spectra at the three beam positions (1 nm wavelength steps). In agreement with the experimental scan of Coenen et al., the spectra peak near 600 nm and 700–730 nm depending on the beam position; the emission maps of Figure 5 are evaluated at 600 and 700 nm (dotted lines).